\UseRawInputEncoding
\documentclass[journal]{IEEEtran}
\usepackage{amsmath, amsfonts}
\usepackage{algorithm}
\usepackage{array}
\usepackage[caption = false, font = footnotesize, labelfont = rm, textfont = rm]{subfig}
\usepackage{textcomp}
\usepackage{stfloats}
\usepackage{url}
\usepackage{verbatim}
\usepackage{graphicx}
\usepackage{cite}
\usepackage{adjustbox}

\usepackage{xcolor}
\usepackage{multirow}
\usepackage{makecell}
\usepackage{amsmath}
\usepackage{algpseudocode}
\usepackage{bm}
\usepackage{booktabs}
\usepackage{hyperref}

\newif\ifshowchanges
\showchangesfalse 
\ifshowchanges

\else

\fi

\begin{document}

\title{DiffCM: Scene- and Pilot-Adaptive Channel Mapping
    via Physics-Inspired Conditional Diffusion
}

\author{Xinyue Jiang, Tong Li, Ning Yang, Zhu Xiao, Ke~Chen,~Zhuo Tang, Kenli Li  
\thanks
{~\textit{(Corresponding authors:~Tong~Li.)}

X.~Jiang, T.~Li, Z.~Tang and K.~Li are with the College of Computer Science and Electronic Engineering, Hunan University, Changsha 410082, China~(e-mail:~\{xyuejiang, tliay, ~ztang,~lkl\}@hnu.edu.cn).

N.~Yang is with the Institute of Automation, Chinese Academy of Sciences,
Beijing 100190, China~(e-mail:~ning.yang@ia.ac.cn).

Z. Xiao is with the College of Computer Science and Electronic Engineering, Hunan University, Changsha 410082, China, and also with Shenzhen Research Institute, Hunan University, Shenzhen 518055, China. ~(e-mail:~zhxiao@hnu.edu.cn).

K.~Chen is with Peng Cheng Laboratory, Shenzhen 518066, China~(e-mail:~chenk02@pcl.ac.cn).

}

}

\maketitle

\begin{abstract}
Accurate channel state information (CSI) acquisition is essential
for reliable signal detection and decoding in wireless systems.
A commonly used approach is channel mapping, which learns to infer the complete
CSI matrix from partial CSI values at pilot locations.
Deep learning has been widely utilized for channel mapping,
but existing methods are usually designed for fixed scenes and pilot patterns,
lacking adaptability to varying propagation environments and pilot configurations.
To address these limitations, we propose DiffCM, a physics-inspired
conditional diffusion framework for scene- and pilot-adaptive channel mapping.
Specifically, DiffCM employs scene-level one-to-many cross-modal contrastive learning,
pairing each physical-environment representation with multiple CSI samples
from the same scene to learn a propagation-oriented scene encoding.
DiffCM further employs a pilot structure encoding mechanism
to encode discrete grid-pilot layouts as phase-scale conditions,
with phase encoding describing each CSI entry's position relative to the pilot grid
and scale encoding specifying the pilot spacing.
This enables the model to reuse position-dependent channel relationships
across pilot patterns.
The scene and pilot representations jointly condition a dual-domain denoising network,
which interleaves multilayer perceptron (MLP) operations along the antenna
and subcarrier dimensions to capture the spatial and frequency correlations,
while applying convolutional operations in the angle-delay domain
to exploit the locally clustered structure of CSI.
Experiments on a multi-scene dataset show that DiffCM reduces NMSE
by 17.43\%--59.33\% and improves cosine correlation by 4.45\%--18.88\%
over the strongest scene-conditioned baseline across different pilot settings.

\end{abstract}


\section{Introduction} 
\label{sec1}

\begin{figure}[tb]
    \centering
    \includegraphics[width=0.9\linewidth]{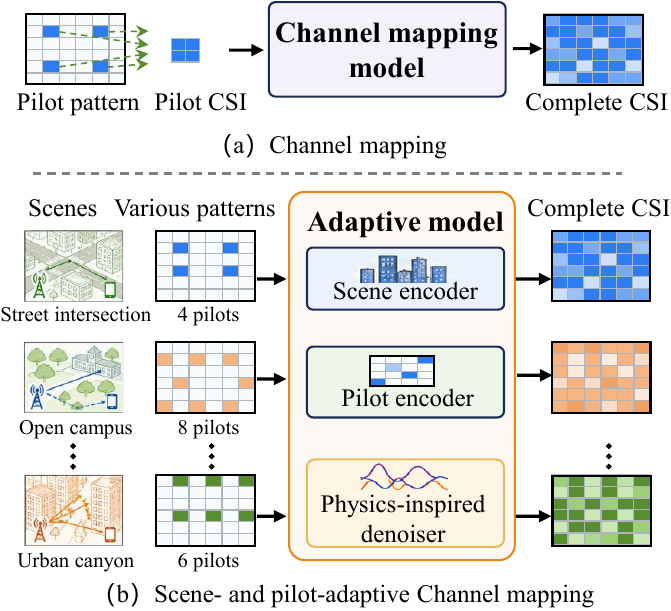}
    \vspace{-2mm}
    \caption{Comparison of conventional channel mapping and scene- and pilot-adaptive
        channel mapping.}
    \vspace{-2mm}
    \label{fig_csi_mapping}
\end{figure}

\IEEEPARstart{C}{hannel} state information (CSI) acquisition is essential
for reliable signal detection and decoding in wireless
systems~\cite{marzetta2010noncooperative,ngo2013energy,li2022d,jiang2024physics}
and can also support wireless sensing~\cite{bai2026passive},
beam management~\cite{wang2026joint}, and energy-efficient
mobile network optimization~\cite{liu2026joint,su2025gennet}.
In practice, CSI is typically acquired by transmitting predefined pilot symbols
and estimating the channel coefficients from the corresponding received
pilot signals~\cite{li2000pilot,kang2024pilot}.
Pilot-based CSI acquisition introduces additional overhead
because pilot symbols are reserved for channel estimation rather than payload
transmission~\cite{park2015iterative,biguesh2006training,zhang2024channel}.
Accurate CSI estimation generally requires a large number of pilots,
and the resulting overhead can become substantial in MIMO-OFDM systems as the numbers
of antennas and subcarriers increase~\cite{larsson2014massive,chen2022m}.
A promising approach for reducing pilot overhead is channel mapping,
as shown in Fig.~\ref{fig_csi_mapping}(a), which reconstructs complete CSI
from partial CSI observations at pilot positions, thereby enabling CSI acquisition
with fewer pilot symbols.

Deep learning has been widely applied to channel mapping because of its strong
nonlinear modeling capability.
Generally, channel mapping is modeled as a prediction problem that takes partial
CSI observations at pilot positions as input and outputs the complete CSI matrix.
Deep learning models serve as the mapping function between the observed
and missing CSI values, and various network architectures, including fully connected
networks~\cite{MLP,CMixer,lin2021antenna,li2025extrapolation}, convolutional
networks~\cite{soltani2019deep,ReEsNet,zhang2024progressive,shen2023superresolution},
and generative models~\cite{SGM,CDM,DMPS}, have been investigated for this purpose.
However, existing deep learning methods are typically trained under fixed
propagation scenes and predefined pilot patterns, making the learned mappings
closely tied to the training environments and pilot configurations.
In practical deployments, wireless systems may encounter diverse propagation
environments and employ different pilot configurations~\cite{3GPP38901,liu2012cost}.
It is necessary to develop channel mapping methods that can adapt
to variations in both propagation scenes and pilot configurations,
as illustrated in Fig.~\ref{fig_csi_mapping}(b).

In this paper, we aim to study scene- and pilot-adaptive channel mapping.
Achieving such channel mapping introduces three key challenges.
\textbf{First}, CSI is influenced by the propagation environment, whose geometry
shapes LoS/NLoS conditions, reflection, scattering, and multipath propagation.
Within each scene, a single geometry corresponds to multiple CSI samples,
and the number of samples varies across scenes.
This variable one-to-many correspondence makes it challenging to associate
scene geometry with the propagation characteristics reflected across its CSI samples,
thereby hindering the learning of a propagation-relevant scene representation.
\textbf{Second}, pilot patterns determine which CSI entries are observed and used
to reconstruct the complete CSI matrix.
A pilot pattern is typically represented as a discrete grid indicating the presence
or absence of a pilot at each position.
Different pilot patterns with different pilot positions and spacings appear
as separate discrete layouts, making it difficult to capture the structural
relationships among pilot patterns.
\textbf{Third}, CSI is not a generic matrix but exhibits inherent
physical characteristics.
In the spatial-frequency domain, the array geometry and directions
of shared propagation paths induce spatial correlations across antennas,
while the delays of these paths induce frequency correlations across subcarriers.
Spatial and frequency correlations manifest differently
along the antenna and subcarrier dimensions, respectively, but remain coupled
through the same underlying propagation parameters.
In the angle-delay domain, the limited number of dominant paths causes CSI
to exhibit local clustering.
These physical characteristics vary substantially across domains
and involve within-domain coupling, making them difficult to exploit
for improved CSI reconstruction.

To address these challenges, we propose DiffCM, a physics-inspired
conditional diffusion framework for scene- and pilot-adaptive channel mapping.
DiffCM takes scene and pilot information as conditions to guide the denoising process
to reconstruct complete CSI.
Specifically, DiffCM extends conventional one-to-one contrastive learning
to a scene-level, one-to-many setting, where the physical-environment representation
of each scene forms positive pairs with multiple CSI samples collected within
that scene, thereby producing a propagation-oriented scene encoding.
To handle varying pilot configurations, DiffCM reformulates discrete grid-pilot
layouts as phase-scale conditions.
The phase component continuously encodes each CSI entry’s position relative
to the pilot grid, while the scale component specifies the pilot spacing.
Together, these two components characterize pilot configurations by their positional
structure and spacing rather than treating each layout as an independent mask.
Finally, DiffCM employs a dual-domain denoising network to exploit the physical
characteristics of CSI in the spatial-frequency and angle-delay domains.
The network alternates MLP operations along the antenna and subcarrier dimensions
to separately capture spatial and frequency correlations and progressively couple them
through interleaved updates.
It transforms the spatial-frequency features to the angle-delay domain and applies
convolutional layers to capture propagation-induced local clusters of CSI matrices.

The main contributions can be summarized as follows:

\begin{itemize}

    \item We investigate scene- and pilot-adaptive channel mapping
        for wireless systems operating across diverse propagation environments
        and pilot configurations.
        To the best of our knowledge, we are the first to jointly address adaptability
        to both scene changes and pilot-pattern variations in channel mapping.

    \item We propose DiffCM, a physics-inspired conditional diffusion framework
        for channel mapping.
        DiffCM employs propagation-oriented scene encoding to extract
        propagation-related scene information and pilot structure encoding
        to characterize different pilot patterns.
        The resulting scene and pilot representations guide
        the diffusion denoising process.
        DiffCM further employs a dual-domain denoising network to exploit the physical
        characteristics of CSI in the spatial-frequency and angle-delay domains,
        thereby improving the performance of CSI reconstruction.

    \item We conduct extensive experiments on a multi-scene dataset to evaluate the performance of DiffCM.
        The results show that DiffCM reduces NMSE by 17.43\%--59.33\%
        and improves cosine correlation by 4.45\%--18.88\% over the strongest
        scene-conditioned baseline across different pilot settings.
        Further experiments demonstrate the zero-shot generalization of DiffCM
        to unseen propagation scenes and pilot patterns.

\end{itemize}

The remainder of this paper is organized as follows.
Section~\ref{sec5} reviews related work.
Section~\ref{sec2} introduces the channel model and formulates
the channel mapping problem.
Section~\ref{sec3} presents the proposed DiffCM.
Section~\ref{sec4} reports the experimental results,
and Section~\ref{sec6} concludes the paper.

\section{Related Work} 
\label{sec5}
Channel mapping aims to infer complete CSI from partially observed CSI. 
Deep learning has been widely adopted for this task because of its strong 
nonlinear mapping capability 
\cite{hu2020deep,wen2025wrf,gao2021deep,guo2023robust}. 
Early studies formulate channel mapping as a supervised regression problem,
where neural networks take received pilot signals or partially observed CSI
as input and directly predict the complete CSI matrix
\cite{ye2017power,MLP,CMixer}.
By minimizing the reconstruction error between the predicted and ground-truth
CSI matrices, these networks learn the nonlinear relationships between
observed and unobserved channel coefficients.
Inspired by image restoration, some methods formulate pilot-based CSI reconstruction 
as an image restoration problem and employ CNN-based models to to exploit
local correlations among neighboring channel coefficients,
enabling the recovery of missing entries through image super-resolution \cite{ReEsNet,soltani2019deep,kumar2023shallow}. 
Transformer-based methods further model dependencies across antenna, 
subcarrier, or temporal dimensions to improve channel estimation performance 
\cite{channel_deduction,kang2024cross,huang2026universal}.

Diffusion models have been introduced into channel estimation 
and reconstruction tasks. The score-based generative method in~\cite{SGM} learns an unsupervised channel prior and combines it with received pilots through 
posterior sampling for MIMO channel estimation. CDM~\cite{CDM} employs a 
U-Net-based conditional diffusion model to reconstruct complete double-RIS 
CSI from partial pilot observations, while DMPS~\cite{DMPS} uses a denoising 
diffusion prior with posterior inference to recover high-dimensional MIMO 
channels. The generative diffusion receiver in~\cite{GDR} further formulates 
MIMO-OFDM reception as a joint channel generation and signal recovery process 
to improve pilot efficiency. Although these methods improve reconstruction accuracy, 
most of them learn fixed pilot patterns and scene-specific mappings, 
making them difficult to adapt to varying pilot settings and propagation environments. 
In this paper, we propose DiffCM 
for adaptive channel mapping across different scenes and pilot patterns.

\section{Preliminaries} 
\label{sec2}

\subsection{Channel Model}
We consider a MIMO-OFDM system in which a base station (BS) equipped
with $N_t$ antennas serves multiple single-antenna users over $N_c$ subcarriers.
Although the BS serves multiple users within a propagation scene,
channel mapping is performed on a per-user basis.
Therefore, we describe the channel between the BS and one user for simplicity.
During wireless propagation, the transmitted signal may reach the user
through multiple paths.
The resulting propagation channel can thus be represented as the superposition
of $P$ propagation paths.
Accordingly, the channel vector at the $n$-th subcarrier can be written as
\begin{equation}
    \mathbf{h}_n
    =
    \sum_{p=1}^{P}
    \alpha_p
    e^{-j2\pi f_n \tau_p}
    \mathbf{a}(f_n,\mathbf{s}_p),
\end{equation}
where $\alpha_p \in \mathbb{C}$, $\tau_p$, and $\mathbf{s}_p$ denote the complex
path gain, propagation delay, and departure direction of the $p$-th path, respectively.
$f_n$ is the frequency of the $n$-th subcarrier.
The array response vector
$\mathbf{a}(f_n,\mathbf{s}_p)\in\mathbb{C}^{N_t}$ is given by
\begin{equation}
    \mathbf{a}(f_n,\mathbf{s}_p)
    =
    \left[
    e^{-j\frac{2\pi f_n}{c}\mathbf{r}_1^{T}\mathbf{s}_p},
    e^{-j\frac{2\pi f_n}{c}\mathbf{r}_2^{T}\mathbf{s}_p},
    \ldots,
    e^{-j\frac{2\pi f_n}{c}\mathbf{r}_{N_t}^{T}\mathbf{s}_p}
    \right]^T,
\end{equation}
where $c$ is the speed of light and $\mathbf{r}_m$ denotes the three-dimensional
position vector of the $m$-th antenna relative to a reference antenna.
For a uniform linear array (ULA), this array response reduces to a phase progression
determined by the antenna spacing and the angle of departure.

By stacking the channel vectors over all subcarriers,
the complete CSI matrix is obtained as
\begin{equation}
    \mathbf{H}
    =
    \left[
    \mathbf{h}_1,
    \mathbf{h}_2,
    \ldots,
    \mathbf{h}_{N_c}
    \right]
    \in \mathbb{C}^{N_t \times N_c}.
\end{equation}
where the $n$-th column $\mathbf{h}_n \in \mathbb{C}^{N_t}$ denotes the channel vector
on the $n$-th subcarrier.
The CSI matrix exhibits inherent spatial and frequency correlations.
Array responses associated with propagation-path directions induce spatial correlation
across antennas, while path delays induce frequency correlation across subcarriers.
Multipath propagation is also shaped by the surrounding environment,
including building layouts and LoS/NLoS conditions.
These spatial-frequency correlations provide the physical basis for reconstructing
the complete CSI matrix from sparse pilot observations, while the environmental
dependence motivates incorporating scene information into channel mapping.

\subsection{Channel Mapping}
Channel mapping aims to reconstruct the complete CSI matrix $\mathbf{H}$
from the CSI observed at pilot positions.
Let $\mathbf{H}_p$ denote the pilot CSI matrix, which retains the CSI values
at pilot positions and sets the remaining entries to zero.
A channel mapping model learns the mapping from $\mathbf{H}_{p}$
to the complete CSI matrix:
\begin{equation}
    \hat{\mathbf{H}} = g_{\theta}(\mathbf{H}_{p}),
\end{equation}
where $g_{\theta}(\cdot)$ denotes the channel mapping model parameterized by $\theta$,
and $\hat{\mathbf{H}}$ is the reconstructed CSI matrix.

However, CSI is strongly affected by the propagation environment.
Different building layouts, LoS/NLoS conditions, and multipath structures can lead
to significant variations in the CSI distribution, making it insufficient to rely only
on pilot-position CSI for accurate reconstruction across scenes.
Therefore, a scene-aware channel mapping problem can be formulated
by incorporating environment-dependent propagation information.
Let $\mathbf{B}$ denote the scene information, such as the building layout.
The objective is to train a model $\mathcal{D}$ with parameters ${\theta}$ to estimate
the complete CSI matrix from both pilot-position CSI and scene information:
\begin{equation}
    \hat{\mathbf{H}}
    =
    \mathcal{D}_{\theta}(\mathbf{H}_{p}, \mathbf{B}).
\end{equation}
The model parameters are optimized by minimizing the reconstruction error
between the completed CSI and the ground-truth CSI:
\begin{equation}
    \theta^{*}
    =
    \arg\min_{\theta}
    \mathbb{E}
    \left[
    \mathcal{L}
    \left(
    \hat{\mathbf{H}},
    \mathbf{H}
    \right)
    \right],
\end{equation}
where $\mathcal{L}(\cdot)$ denotes the reconstruction loss.
This formulation enables the model to exploit both sparse pilot-position CSI
and scene-dependent propagation information for channel mapping
in diverse wireless environments.

In this paper, we formulate MIMO-OFDM channel mapping
as a conditional diffusion process.
Given the known pilot-position CSI $\mathbf{H}_p$ and the scene geometry $\mathbf{B}$,
the goal is to recover the complete CSI matrix $\mathbf{H}$ by modeling
the conditional distribution of complete CSI as
\begin{equation}
    p_{\theta}(\mathbf{H}\mid \mathbf{H}_p,\mathbf{B}).
\end{equation}
Different from deterministic channel mapping methods that directly regress
the complete CSI from pilot-position channel values, DiffCM progressively reconstructs
$\mathbf{H}$ through conditional denoising.
At each reverse diffusion step, the denoising network takes the noisy CSI sample
$\mathbf{H}_t$ and timestep $t$ as inputs and uses the scene representation
and encoded pilot condition to estimate the clean CSI matrix $\mathbf{H}_0$.

\begin{figure*}[tb]
    \centering
    \includegraphics[width=0.95\linewidth]{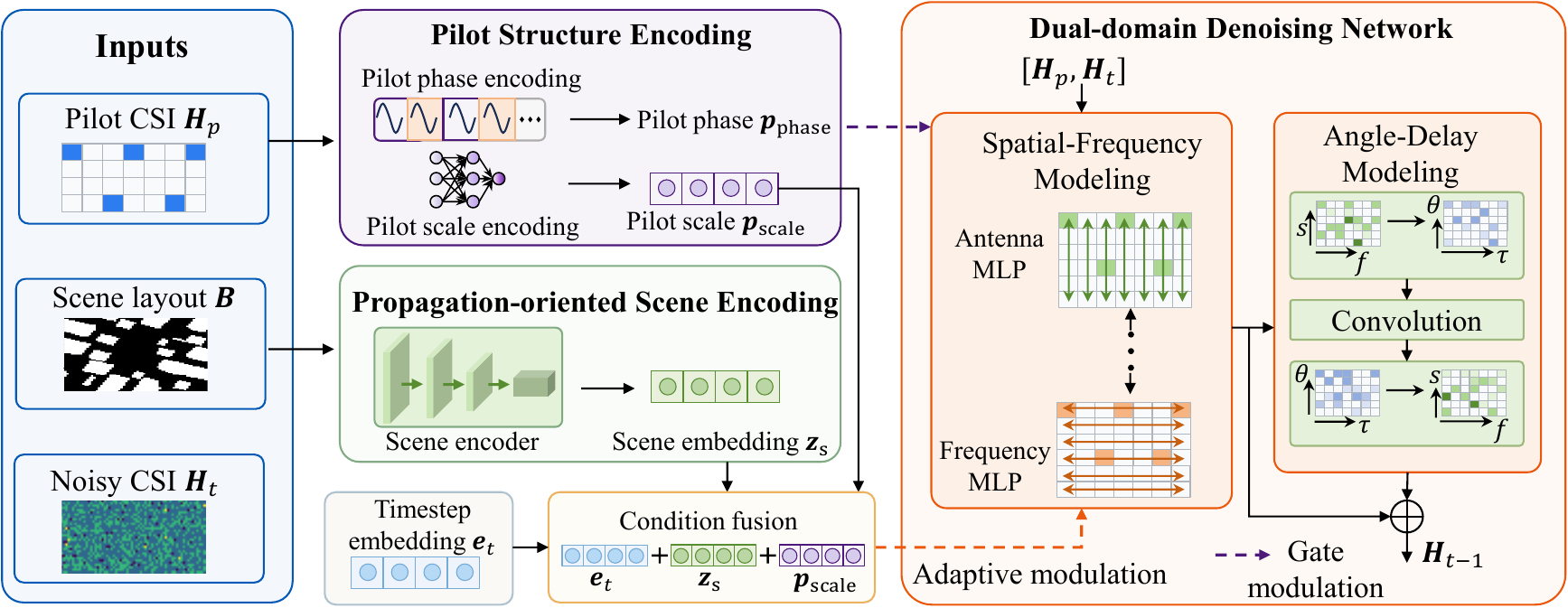}
    \caption{The overview of the proposed DiffCM.}
    \label{fig_overview}
\end{figure*}

\section{DiffCM} 
\label{sec3}

\subsection{Overview}

The overview of DiffCM is shown in Fig.~\ref{fig_overview},
which illustrates one denoising step.
DiffCM consists of three modules: propagation-oriented scene encoding,
pilot structure encoding, and a dual-domain denoising network.
The propagation-oriented scene encoding module maps scene layout $\mathbf{B}$
into a scene embedding $\mathbf{z}_s$.
The pilot structure encoding module generates a pilot phase representation
$\mathbf{p}_{\mathrm{phase}}$ and a pilot scale representation
$\mathbf{p}_{\mathrm{scale}}$.
The former describes the relative positions of antenna-subcarrier locations within
the pilot grid and is injected into the denoising network through gate modulation,
while the latter characterizes the pilot spacings.
The pilot scale representation, scene representation, and timestep embedding are fused
to adaptively modulate the denoising network.
The dual-domain denoising network first processes the input using interleaved antenna-
and frequency-domain MLP operations to capture spatial-frequency correlations.
The intermediate spatial-frequency CSI representations are then transformed
into the angle-delay domain and refined by convolutional layers to exploit the sparse
and locally clustered structures of CSI.
The angle-delay-domain features are transformed back and fused
with the spatial-frequency features through residual addition.
These modules jointly incorporate scene and pilot information
into the denoising process, enabling DiffCM to reconstruct complete CSI
under different propagation scenes and pilot configurations.


\subsection{Propagation-Oriented Scene Encoding}
The surrounding environment shapes wireless
propagation~\cite{jiang2025unirm,jiang2026pihg}.
Different building layouts alter LoS/NLoS conditions and multipath structures,
resulting in distinct CSI characteristics across scenes.
Recent studies combine spatial and semantic information about a scene
to predict how signal strength varies across
locations~\cite{huang2026diffrm,yang2026bridging}.
This motivates us to extract scene information from building layouts
to guide channel reconstruction.
Simply encoding the building map as an additional input feature may capture
geometric appearance, but it does not explicitly encourage the learned representation
to reflect the CSI characteristics of the scene.
As a result, the learned scene condition may remain weakly related
to the underlying propagation characteristics.
To address this issue, we align the scene geometry representation with the CSI
representation of the corresponding propagation scene by contrastive learning
so that the scene geometry encoder learns to extract propagation-oriented environment
features from building layouts.
The main difficulty is that the scene geometry and CSI data is not a direct
entry-level mapping relationship.
A building map describes the overall spatial structure of a scene, whereas
the corresponding CSI data consist of multiple CSI matrices
at different user locations.

\begin{figure}[tb]
    \centering
    \includegraphics[width=0.95\linewidth]{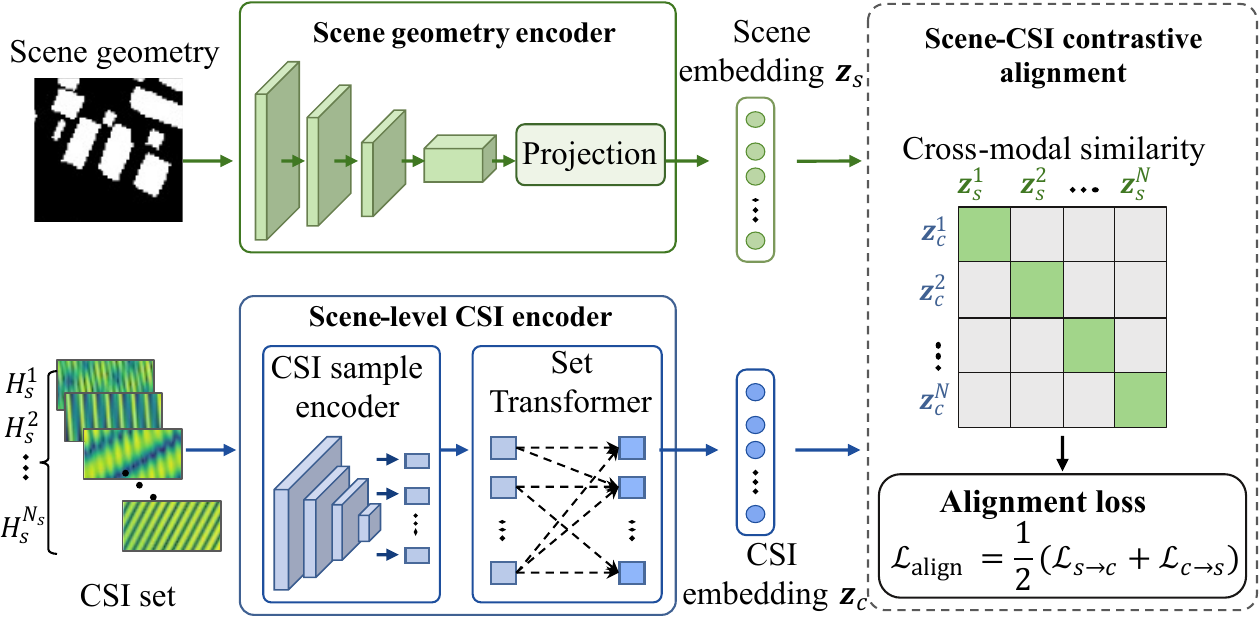}
    \caption{Illustration of scene propagation prior learning via aligning
        scene geometry with scene-level CSI distribution.}
    \label{fig_scen_encoder}
\end{figure}

A building map describes the overall spatial structure of a scene, whereas the
corresponding CSI data consist of multiple CSI matrices at different user locations.
For the $s$-th scene, let $\mathbf{B}_s \in \mathbb{R}^{W \times H}$ denote
its building layout, and the CSI data collected from this scene are organized as a set
$ \mathcal{H}_s =
    \left\{
    \mathbf{H}_s^1,
    \mathbf{H}_s^2,
    \ldots,
    \mathbf{H}_s^{N_s}
    \right\}$,
where each CSI matrix $\mathbf{H}_s^i \in \mathbb{R}^{N_t \times N_c \times 2}$
corresponds to a channel realization at a user location.
$N_s$ represents the number of CSI matrices.
We introduce a scene encoder $E_B(\cdot)$ and a scene-level CSI encoder $E_C(\cdot)$
to map the two modalities into
\begin{equation}
    \mathbf{z}_s = E_B(\mathbf{B}_s), \qquad
    \mathbf{z}_c = E_C(\mathcal{H}_s).
\end{equation}
where $\mathbf{z}_s$ is the scene geometry embedding and $\mathbf{z}_c$
is the scene-level CSI embedding.

\subsubsection{Scene Geometry Encoder}
The scene geometry encoder maps the building layout into a compact scene embedding.
Specifically, a lightweight residual convolutional network extracts
hierarchical geometric features through convolution and downsampling,
which are then flattened and projected into the latent space:
\begin{equation}
    \mathbf{z}_s =
    \mathbf{W}_B
    \operatorname{Flatten}
    \left(
        f_B(\mathbf{B}_s)
    \right),
\end{equation}
where $f_B(\cdot)$ denotes the residual convolutional network and $\mathbf{W}_B$
is a learnable projection matrix.
The scene geometry encoder is encouraged to extract propagation-relevant environment
features from building layouts by aligning with the scene-level CSI.

\subsubsection{Scene-Level CSI Encoder}
The scene-level CSI encoder summarizes the CSI set $\mathcal{H}_s$ to provide
a supervision signal for learning propagation-related scene representations.
Since the CSI sample order carries no propagation-related information and the number
of samples may vary across scenes, the encoder should be permutation-invariant.
To encode $\mathcal{H}_s$, we randomly sample $K$ CSI matrices from the set.
Each CSI matrix is first encoded by a CSI sample encoder $\phi(\cdot)$,
and the resulting sample embeddings are aggregated by a Set Transformer
$\psi(\cdot)$~\cite{set_transformer}:
\begin{equation}
    \mathbf{z}_c
    =
    \psi
    \left(
    \left\{
    \phi(\mathbf{H}_s^{i_k})
    \right\}_{k=1}^{K}
    \right).
\end{equation}
The Set Transformer models interactions among CSI samples through self-attention
and uses permutation-invariant pooling to produce an order-invariant
scene-level CSI representation.
This set-based encoder allows the encoder to summarize the propagation characteristics
reflected by multiple CSI realizations in the scene.

\subsubsection{Scene--CSI Alignment}
We employ bidirectional cross-modal contrastive learning \cite{radford2021learning}
to align the scene geometry and scene-level CSI embeddings,
as shown in Fig.~\ref{fig_scen_encoder}.
For a batch of $N$ scenes, we construct positive pairs by matching the $i$-th
scene embedding $\mathbf{z}_s^i$ with the corresponding scene-level CSI embedding
$\mathbf{z}_c^i$, while treating cross-scene combinations as negative pairs.
The scene-to-CSI contrastive loss is defined as
\begin{equation}
    \mathcal{L}_{s\rightarrow c}
    =
    -
    \frac{1}{N}
    \sum_{i=1}^{N}
    \log
    \frac{
        \exp\left(
            {\mathbf{z}_s^i}^{T}\mathbf{z}_c^i / \tau
        \right)
    }{
        \sum_{j=1}^{N}
        \exp\left(
            {\mathbf{z}_s^i}^{T}\mathbf{z}_c^j / \tau
        \right)
    },
\end{equation}
and the CSI-to-scene contrastive loss is
\begin{equation}
    \mathcal{L}_{c\rightarrow s}
    =
    -
    \frac{1}{N}
    \sum_{i=1}^{N}
    \log
    \frac{
        \exp\left(
            {\mathbf{z}_c^i}^{T}\mathbf{z}_s^i / \tau
        \right)
    }{
        \sum_{j=1}^{N}
        \exp\left(
            {\mathbf{z}_c^i}^{T}\mathbf{z}_s^j / \tau
        \right)
    },
\end{equation}
where $\tau=0.07$ is the temperature parameter.
The final alignment loss is
\begin{equation}
    \mathcal{L}_{\mathrm{align}}
    =
    \frac{1}{2}
    \left(
        \mathcal{L}_{s\rightarrow c}
        +
        \mathcal{L}_{c\rightarrow s}
    \right).
\end{equation}
This objective encourages the scene geometry encoder to produce embeddings
that approach the CSI embeddings of the corresponding scenes and distinct
from those of other scenes.

\subsection{Pilot Structure Encoding}
\begin{figure}[tb]
    \centering
\includegraphics[width=0.95\linewidth]{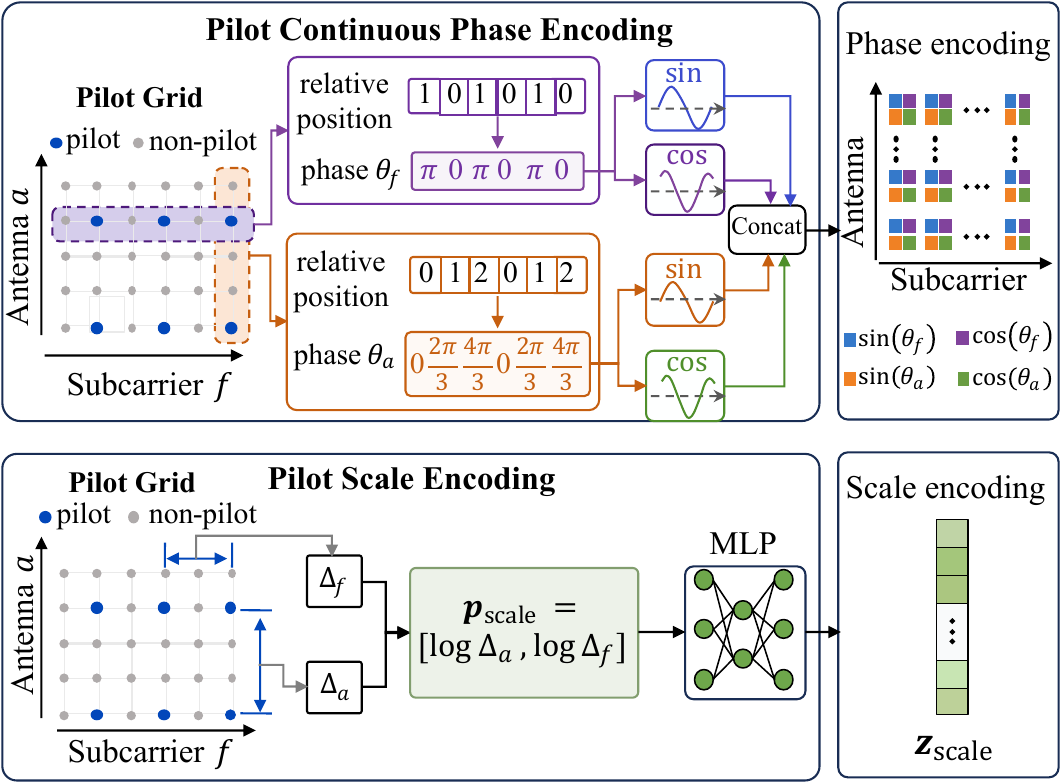}
    \caption{Illustration of the pilot structure encoding.}
    \label{fig_pilot_encoder}
\end{figure}

Pilot structure encoding aims to improve the adaptability
to different pilot configurations.
Existing channel mapping methods often treat different pilot patterns
as discrete grids indicating the presence or absence of a pilot at each position,
which may cause the model to memorize the fixed pilot configurations
and generalize poorly to unseen pilot spacings.
We observe that regular grid pilots can be uniformly formulated
as a continuous sampling operator parameterized by the antenna-frequency domain
pilot spacings $(\Delta_a, \Delta_f)$.
Based on this observation, we propose a pilot phase-scale encoding mechanism,
as shown in Fig.~\ref{fig_pilot_encoder}.
Specifically, the continuous phase encoding represents each antenna-subcarrier
position by its relative phase within the current grid pilot structure
and uses sinusoidal functions to form a continuous local condition.
The pilot scale encoding further maps the pilot spacings into a scale condition
for modulating the denoising network.
This design reformulates different pilot patterns from discrete mask categories into
phase-scale conditions that encode the periodic relative-position structure and pilot
spacing of each grid, thereby facilitating generalization to unseen pilot patterns.

\subsubsection{Pilot Continuous Phase Encoding}
The pilot continuous phase encoding is designed to describe the relative position
of each CSI entry with respect to the current grid pilot structure.
For an antenna-subcarrier position $(a,f)$, where $a=0,\ldots,N_t-1$
and $f=0,\ldots,N_c-1$, let $o_a$ and $o_f$ denote the starting offsets
of the pilot grid in the antenna and subcarrier dimensions, respectively.
We compute the normalized phase of position $(a,f)$ within the antenna-domain
and frequency-domain pilot spacing as
\begin{equation}
    \theta_a
    =
    2\pi
    \frac{
    (a-o_a)\bmod \Delta_a
    }{
    \Delta_a
    },
\end{equation}
and
\begin{equation}
    \theta_f
    =
    2\pi
    \frac{
    (f-o_f)\bmod \Delta_f
    }{
    \Delta_f
    } .
\end{equation}
The phase encoding at position $(a,f)$ is defined as
\begin{equation}
    \mathbf{p}_{\mathrm{phase}}(a,f)
    =
    \left[
    \sin\theta_a,
    \cos\theta_a,
    \sin\theta_f,
    \cos\theta_f
    \right].
\end{equation}
This encoding provides a continuous description of the relative position
within each pilot sampling interval.
The sine-cosine pair uniquely identifies each phase on the unit circle
while preserving the cyclic structure of grid pilots.
Applying the same encoding rule across different pilot intervals helps the model
capture shared relative-position relationships and adapt to unseen pilot patterns.

\subsubsection{Pilot Scale Encoding}
While the continuous phase encoding indicates the relative position of each entry
under the current grid pilot pattern, it does not explicitly describe the actual
scale of the pilot interval.
Therefore, we further introduce a pilot scale encoding to inform the model
of the sparsity level of the current pilot pattern.
For a grid pilot pattern with intervals $\Delta_a$ and $\Delta_f$,
we define the raw scale descriptor as
$\mathbf{p}_{\mathrm{scale}}=\left[\log \Delta_a,\log \Delta_f\right]$.
The logarithmic form reduces the dynamic range of pilot intervals
and provides a smooth representation of pilot spacing variations.
The raw scale descriptor is then encoded into a global scale embedding
through an MLP module.
The scale embedding is used as a global pilot-structure condition and is fused
with other global conditions in the conditional denoising process.

\subsection{Dual-Domain Denoising Network}
\begin{figure}[tb]
    \centering
    \includegraphics[width=0.95\linewidth]{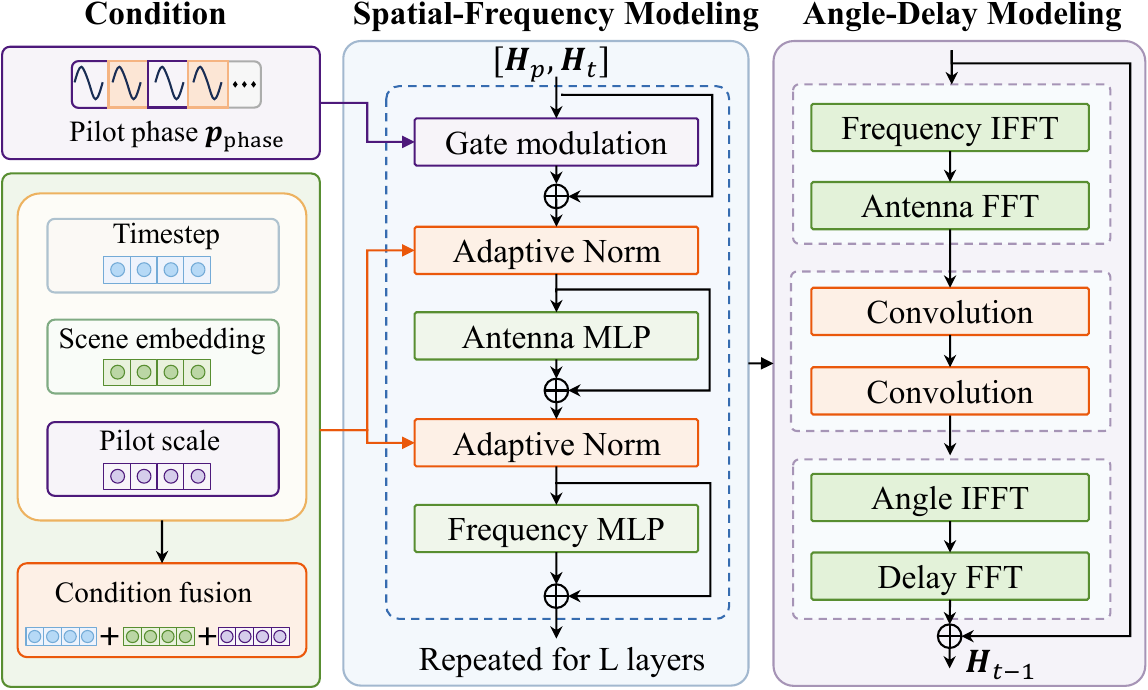}
    \caption{Architecture of the dual-domain denoising network.
    }
    \label{fig_denoising_network}
\end{figure}

The dual-domain denoising network performs conditional CSI denoising
by jointly modeling the spatial-frequency domain and the angle-delay domain,
as shown in Fig. ~\ref{fig_denoising_network}.
In the antenna-subcarrier domain, interleaved MLP-based mixing captures
spatial correlations across antennas and frequency correlations across subcarriers.
In the angle-delay domain, a lightweight convolutional module exploits sparse
and locally clustered structures in the angle-delay domain.
The refined angle-delay features are then transformed back and fused
with the spatial-frequency prediction to produce the denoised CSI.

\subsubsection{Spatial-Frequency Modeling}
MIMO-OFDM CSI exhibits coupled spatial and frequency correlations.
Array geometry and path directions determine the spatial responses across antennas,
while propagation delays induce frequency-selective responses across subcarriers.
Although spatial and frequency correlations manifest differently along the two
dimensions, they remain coupled through the same underlying propagation parameters.
Inspired by the interleaved modeling strategy in~\cite{CMixer}, we interleave MLP
operations along the antenna and subcarrier dimensions within the denoising backbone
to capture these correlations.



Let $\mathbf{X}_l \in \mathbb{R}^{N_t \times N_c \times d}$ denote the hidden
CSI feature at the $l$-th layer, where $d$ is the feature dimension.
The antenna-dimension MLP first updates the feature as
\begin{equation}
\mathbf{V}_l
=
\mathbf{X}_l
+
\mathcal{M}_{a}^{l}
\left(
\operatorname{Norm}(\mathbf{X}_l);
\mathbf{c}
\right),
\end{equation}
followed by the subcarrier-dimension update
\begin{equation}
\mathbf{X}_{l+1}
=
\mathbf{V}_l
+
\mathcal{M}_{f}^{l}
\left(
\operatorname{Norm}(\mathbf{V}_l);
\mathbf{c}
\right),
\end{equation}
where $\mathcal{M}_{a}^{l}(\cdot)$ and $\mathcal{M}_{f}^{l}(\cdot)$
denote the antenna- and subcarrier-dimension MLPs, respectively,
and $\mathbf{c}$ is the global conditioning vector.
Alternating these operations enables information exchange between the two dimensions
and forms the spatial-frequency backbone for conditional CSI denoising.

\subsubsection{Angle-Delay Modeling}
With a finite number of propagation paths or clusters, the CSI
in angle-delay representation is usually concentrated and exhibits
sparsity~\cite{kuai2019structured,wen2018deep}.
This motivates us to refine the CSI representation in the angle-delay domain,
where locally clustered structures can be more explicitly captured.
Let $\widehat{\mathbf{H}}_{\mathrm{SF}}$ denote the CSI prediction generated
by the spatial-frequency backbone.
We transform it into the angle-delay domain and refine the resulting representation:
\begin{equation} 
    \widehat{\mathbf{H}}_{\mathrm{AD}}
    =
    \mathcal{R}_{\mathrm{AD}}
    \left(
        \mathcal{T} \left( \widehat{\mathbf{H}}_{\mathrm{SF}} \right)
    \right) ,
\end{equation}
where $\mathcal{T}(\cdot)$ denotes the angle-delay transform, implemented by applying
an IFFT along the subcarrier dimension and an FFT along the antenna dimension.
$\mathcal{R}_{\mathrm{AD}}(\cdot)$ is a lightweight convolutional module
that captures locally clustered structures.
The refined angle-delay representation $\widehat{\mathbf{H}}_{\mathrm{AD}}$
is then transformed back to the spatial-frequency domain and fused
with $\widehat{\mathbf{H}}_{\mathrm{SF}}$ through a residual connection.

\subsection{Conditional Denoising}
The denoising network incorporates conditional information through gate modulation
and global adaptive modulation.
The pilot CSI $\mathbf{H}_p$ and phase representation, $\mathbf{p}_{\mathrm{phase}}$
retaining the sample-specific channel observations and relative-position guidance,
are injected into the hidden features.
The scene embedding $\mathbf{z}_s$ and scale representation
$\mathbf{p}_{\mathrm{scale}}$, providing scene-dependent propagation information
and pilot-spacing information, are combined with the timestep embedding
to form the global condition.
The pilot CSI and pilot phase representation are injected into each denoising layer
through a gated residual connection:
\begin{equation}
    \mathbf{X}'_l
    =
    \mathbf{X}_l
    +
    \mathbf{G}_l
    \odot
    \Phi_l
    \left(
        \left[
            \mathbf{H}_p,
            \mathbf{p}_{\mathrm{phase}}
        \right]
    \right),
\end{equation}
where $\mathbf{X}_l$ and $\mathbf{X}'_l$ denote the hidden features before
and after conditioning, respectively, and $\Phi_l(\cdot)$ is a learnable projection,
and $\mathbf{G}_l$ is a data-dependent gate.
The scene embedding and pilot-scale representation are incorporated together
with the timestep embedding:
\begin{equation}
    \mathbf{c}
    =
    \phi_t(t)
    +
    \phi_s(\mathbf{z}_s)
    +
    \phi_p(\mathbf{p}_{\mathrm{scale}}),
\end{equation}
where $\phi_t(\cdot)$, $\phi_s(\cdot)$, and $\phi_p(\cdot)$ are learnable projections.
Following the AdaLN-Zero conditioning in DiT~\cite{DiT}, $\mathbf{c}$ is employed
to adaptively modulate each denoising layer.


\subsection{Training Objective and Efficient Inference}
DiffCM directly predicts the complete CSI matrix.
The training objective is to optimize the normalized mean squared error (NMSE)
between the predicted CSI and the ground-truth CSI.
Although DiffCM improves channel mapping accuracy and generalization with conditional
diffusion, iterative reverse sampling incurs substantial inference latency.
To enable efficient CSI reconstruction, we apply progressive distillation~\cite{PD}
to reduce the number of denoising steps.
At each distillation stage, a student denoiser is trained to reproduce two consecutive
deterministic teacher steps with a single step, progressively accelerating inference
while preserving the learned conditional propagation prior.
We finally get a one-step DiffCM for channel mapping.
\section{Experiments} 
\label{sec4}

\subsection{Experiment Settings}

We evaluate the proposed DiffCM on the open-source DeepMIMO dataset~\cite{DeepMIMO}.
DeepMIMO provides ray-tracing-based MIMO-OFDM channel data generated from realistic
wireless environments, making it suitable for evaluating channel mapping
across different propagation scenes.
Using existing DeepMIMO v4 scenario configurations, we generate channel samples
from 1004 non-overlapping regions covering diverse building layouts,
user distributions, and LoS/NLoS conditions.
Each region is represented by a $64 \times 64$ spatial grid.
Among these regions, 954 are designated as seen regions, where CSI samples
are spatially partitioned into disjoint training and test sets at a ratio of 8:2.
This multi-scene dataset enables a comprehensive evaluation of DiffCM
and the baselines across diverse wireless environments.
The remaining 50 regions are entirely excluded from training and reserved
for evaluating generalization to unseen scenes.
The detailed dataset properties are summarized in Table~\ref{tab_dataset}.

We first pretrain the scene encoder via cross-modal contrastive
learning using only training samples from the 954 seen regions.
We then freeze the scene encoder and precompute the
scene embeddings.
Conditioned on these embeddings, the denoising network is jointly
trained across multiple regions and pilot configurations
with $T=500$ diffusion timesteps.
For efficient inference, we initialize progressive distillation
with a 256-step DDIM sampler~\cite{DDIM} and successively halve the number
of sampling steps following the sequence
$256 \rightarrow 128 \rightarrow 64 \rightarrow 32 \rightarrow 16
\rightarrow 8 \rightarrow 4 \rightarrow 2 \rightarrow 1$,
resulting in a one-step diffusion sampler for channel mapping.


\begin{table}[tb]
    \centering      

    \caption{Properties and settings for the DeepMIMO dataset. }   
    \footnotesize
    \begin{tabular}{c|c}  
    \toprule
        \textbf{Properties}   & \textbf{Value}\\
        \hline
        Number of Regions  &1004 \\
        Region Size  &64$\times$64 \\
        Number of antennas &32 \\
        Antenna array form &ULA \\
        Number of subcarriers&64\\
        Number of paths&25 \\
        Carrier frequency&3.5 GHz \\
        Bandwidth&20 MHz \\
        \bottomrule                                         
    \end{tabular}
    \label{tab_dataset}
\end{table}

\begin{table}[!t]
\centering
\caption{Channel Mapping Performance Under various pilot settings. `$p\times q$'
    denotes pilot with $p$ antennas and $q$ subcarriers.}   
\label{tab_overall}
\footnotesize
\setlength{\tabcolsep}{0pt}
\begin{tabular*}{\columnwidth}{@{\extracolsep{\fill}}*{7}{c}}
\toprule  

\multirow{2}{*}{\textbf{Methods}}
 &\multicolumn{2}{c}{\textbf{2$\times$4}}
 &\multicolumn{2}{c}{\textbf{4$\times$8}}
 &\multicolumn{2}{c}{\textbf{8$\times$16}}\\

 \cmidrule(lr){2-3} \cmidrule(lr){4-5} \cmidrule(lr){6-7}

 &{NMSE}$\downarrow$  & ${\rho}\uparrow$
 &{NMSE}$\downarrow$  & ${\rho}\uparrow$
 &{NMSE}$\downarrow$  & ${\rho}\uparrow$\\

\cmidrule(lr){1-1} \cmidrule(lr){2-3} \cmidrule(lr){4-5} \cmidrule(lr){6-7}

Interpolation	&{1.4539} 	&{0.1418} 	&{1.4367} 	&{0.2084}	&{1.2236} 	&{0.4100}	\\
MLP \cite{MLP}	&{0.8173} 	&{0.4696} 	&{0.4592} 	&{0.7500}	&{0.2725} 	&{0.8565}	\\
ReEsNet \cite{ReEsNet}	&{0.9531} 	&{0.3317} 	&{0.7799} 	&{0.5204}	&{0.3790} 	&{0.7889}	\\
CMixer \cite{CMixer}	&{0.7667} 	&{0.5033} 	&{0.3380} 	&{0.8061}	&{0.1765} 	&{0.9030}	\\
CDM	\cite{CDM} &{1.8773} 	&{0.0685} 	&{1.5088} 	&{0.2503}	&{0.8041} 	&{0.5986}	\\
DMPS \cite{DMPS}	&{1.1245} 	&{0.2206} 	&{1.0702} 	&{0.2719}	&{0.7660} 	&{0.4356}	\\
CMixer+Scene 	&\underline{0.6454} 	&\underline{0.6372} 	&\underline{0.3128} 	&\underline{0.8423}	&\underline{0.1286} 	&\underline{0.9332}	\\
MLP+Scene 	&{0.7173} 	&{0.5709} 	&{0.3740} 	&{0.8116}	&{0.1736} 	&{0.9081}	\\
ReEsNet+Scene 	&{0.9212} 	&{0.3864} 	&{0.6514} 	&{0.6254}	&{0.2766} 	&{0.8584}	\\
\textbf{DiffCM}	&\textbf{0.5329} 	&\textbf{0.7575} 	&\textbf{0.1971} 	&\textbf{0.9087}	&\textbf{0.0523} 	&\textbf{0.9747}	\\
\midrule
\textbf{Improv.}	& \textbf{17.43\%} 	& \textbf{18.88\%} 	& \textbf{36.99\%} 	& \textbf{7.88\%}	& \textbf{59.33\%} 	& \textbf{4.45\%}	\\
\bottomrule   
\end{tabular*}
\end{table}

\subsection{Baselines and Metrics}
The following baseline methods are compared:
\begin{itemize}
    \item \textbf{Interpolation}.
        We include classical interpolation as a representative non-learning baseline,
        as it is widely used in pilot-based channel estimation.

    \item \textbf{MLP}~\cite{MLP}.
        This method employs a fully connected neural network to learn the nonlinear
        mapping between partially observed and complete channels.

    \item \textbf{ReEsNet}~\cite{ReEsNet}.
        ReEsNet treats pilot-aided OFDM channel estimation as an image
        super-resolution problem and employs a residual CNN for CSI reconstruction.

    \item \textbf{CMixer}~\cite{CMixer}.
        CMixer is a complex-domain MLP-Mixer that alternately mixes spatial
        and frequency features to perform lightweight MIMO-OFDM channel mapping.

    \item \textbf{CDM}~\cite{CDM}.
        CDM uses a U-Net-based conditional diffusion model, where partial pilot
        observations guide the reverse denoising process to generate the complete CSI.

    \item \textbf{DMPS}~\cite{DMPS}.
        DMPS uses a pretrained diffusion model as a generative channel prior
        and performs posterior sampling with measurement consistency
        for channel estimation.

\end{itemize}
All baselines are appropriately tuned for the dataset.
Due to their fixed-pattern designs, CMixer, MLP, and ReEsNet are trained
separately for each pilot pattern.
We additionally evaluate their scene-conditioned variants using the same
scene embedding and AdaLN modulation as DiffCM.
CDM and DMPS are trained across multiple pilot patterns
under the same setting as DiffCM.

We use normalized mean square error (NMSE) and cosine correlation
$\rho$ \cite{channel_deduction} as the evaluation metrics,
which are defined as
\begin{equation}
    \mathrm{NMSE}
    =
    \mathbb{E}
    \left\{
    \frac{\left\| \mathbf{H}-\hat{\mathbf{H}} \right\|_2^2}
    {\left\| \mathbf{H} \right\|_2^2}
    \right\},
\end{equation}
and 
\begin{equation}
    \rho
    =
    \mathbb{E}
    \left\{
    \frac{1}{N_c}
    \sum_{m=1}^{N_c}
    \frac{
    \left| \hat{\mathbf{h}}_m^H \mathbf{h}_m \right|
    }
    {
    \left\| \hat{\mathbf{h}}_m \right\|_2
    \left\| \mathbf{h}_m \right\|_2
    }
    \right\},
\end{equation}
where $\mathbf{h}_m$ and $\hat{\mathbf{h}}_m$ denote the ground-truth
and completed CSI vectors at the $m$-th subcarrier, respectively,
and $N_c$ is the number of subcarriers.
A lower NMSE and a higher $\rho$ indicate better channel mapping performance.

\subsection{Overall Performance}
Table~\ref{tab_overall} reports the average channel mapping performance
under different pilot settings.
As shown in the table, DiffCM achieves the best performance in both NMSE
and cosine correlation $\rho$ across all pilot settings.
Under the sparse $2\times4$ pilot setting, DiffCM obtains an NMSE of $0.5329$
and a $\rho$ of $0.7575$, corresponding to a $17.43\%$ NMSE reduction
and an $18.88\%$ correlation improvement over the best baseline.
When the pilot density increases, the performance of most methods improves due
to the availability of more observed channel entries.
More importantly, DiffCM still maintains clear and consistent advantages.
Specifically, DiffCM reduces NMSE by $36.99\%$ and $59.33\%$
under the $4\times8$ and $8\times16$ pilot settings, respectively,
while improving cosine correlation by $7.88\%$ and $4.45\%$.
These results show that DiffCM can effectively exploit both pilot observations
and scene information, enabling accurate channel mapping under diverse
propagation environments and pilot configurations.

\begin{table}[!t]
\centering
\caption{Channel Mapping Performance in Unseen Scenes.}   
\label{tab_general_scen}
\footnotesize
\setlength{\tabcolsep}{0pt}
\begin{tabular*}{\columnwidth}{@{\extracolsep{\fill}}*{7}{c}}
\toprule  

\multirow{2}{*}{\textbf{Methods}}
 &\multicolumn{2}{c}{\textbf{2$\times$4}}
 &\multicolumn{2}{c}{\textbf{4$\times$8}}
 &\multicolumn{2}{c}{\textbf{8$\times$16}}\\

 \cmidrule(lr){2-3} \cmidrule(lr){4-5} \cmidrule(lr){6-7}

 &{NMSE}$\downarrow$  & ${\rho}\uparrow$
 &{NMSE}$\downarrow$  & ${\rho}\uparrow$
 &{NMSE}$\downarrow$  & ${\rho}\uparrow$\\

\cmidrule(lr){1-1} \cmidrule(lr){2-3} \cmidrule(lr){4-5} \cmidrule(lr){6-7}

Interpolation	&{1.4599} 	&{0.1312} 	&{1.462} 	&{0.1968}	&{1.2813} 	&{0.3555}	\\
MLP \cite{MLP}	&{0.8543} 	&{0.4552} 	&{0.5423} 	&{0.7025}	&{0.3037} 	&{0.8419}	\\
ReEsNet \cite{ReEsNet}	&{0.9521} 	&{0.3719} 	&{0.7994} 	&{0.5350}	&{0.4376} 	&{0.7661}	\\
CMixer \cite{CMixer}	&{0.8314} 	&{0.4591} 	&{0.4220} 	&{0.7632}	&{0.2099} 	&{0.8909}	\\
CDM	\cite{CDM} &{1.8920} 	&{0.0595} 	&{1.5220} 	&{0.2425}	&{0.7882} 	&{0.6064}	\\
DMPS \cite{DMPS}	&{1.1364} 	&{0.2189} 	&{1.0828} 	&{0.2667}	&{1.1784} 	&{0.3215}	\\
CMixer+Scene	& \underline{0.7553} & \underline{0.6527} & \underline{0.3347} & \underline{0.8346}
    & {0.2108} & {0.8925} \\
MLP+Scene	& {0.7832} & {0.5548} & {0.4061} & {0.7992}
    & \underline{0.1409} & \underline{0.9246} \\
ReEsNet+Scene	& {0.9301} & {0.4048} & {0.7726} & {0.5666}
    & {0.4003} & {0.7962} \\
\textbf{DiffCM}	&\textbf{0.6763} 	&\textbf{0.7043} 	&\textbf{0.2827} 	&\textbf{0.8700}	&\textbf{0.0962} 	&\textbf{0.9550}	\\
\midrule
\textbf{Improv.} & \textbf{10.46\%} & \textbf{7.90\%} & \textbf{15.54\%} & \textbf{4.24\%}
    & \textbf{31.74\%} & \textbf{3.29\%} \\
\bottomrule   
\end{tabular*}
\end{table}

\begin{figure}[tb]
    \centering
    \subfloat[2$\times$4]{\includegraphics[width=0.49\linewidth]{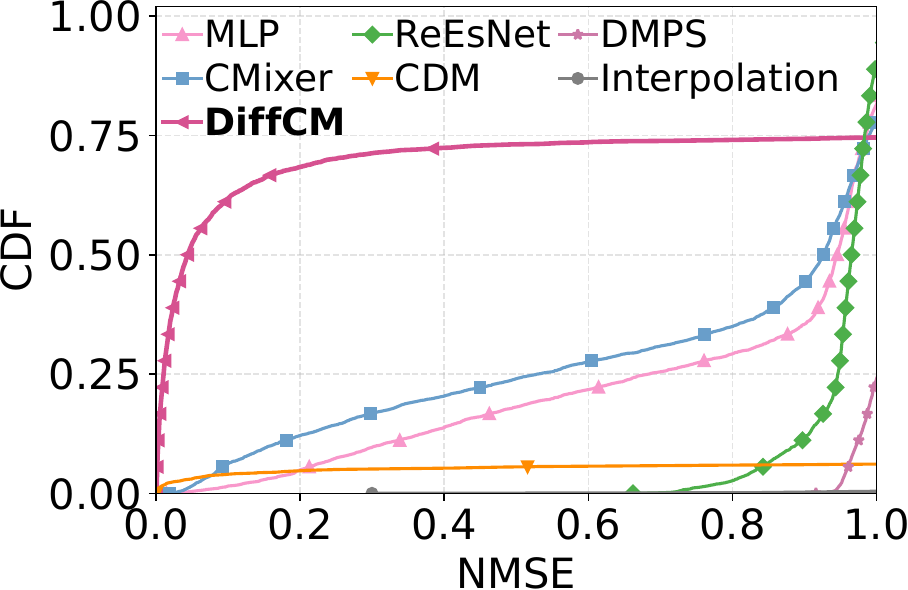} \label{fig_2x4_cdf}} 
    \subfloat[8$\times$16]{\includegraphics[width=0.49\linewidth]{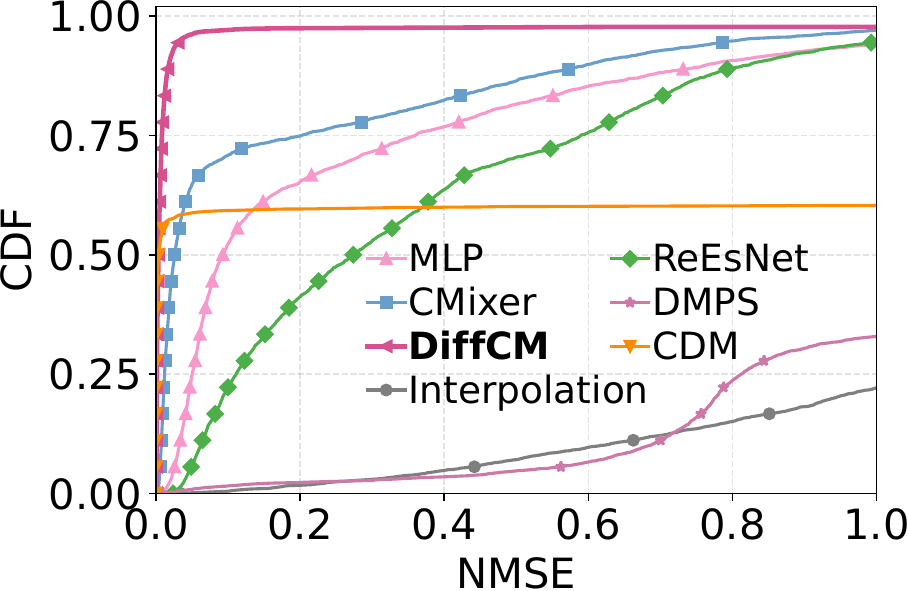}\label{fig_8x16_cdf}} 
    \caption{CDF of NMSE under different pilot configurations.}
    \label{fig_cdf}
\end{figure}

\begin{figure}[tb]
    \centering
    \subfloat[2$\times$4]{\includegraphics[width=0.49\linewidth]{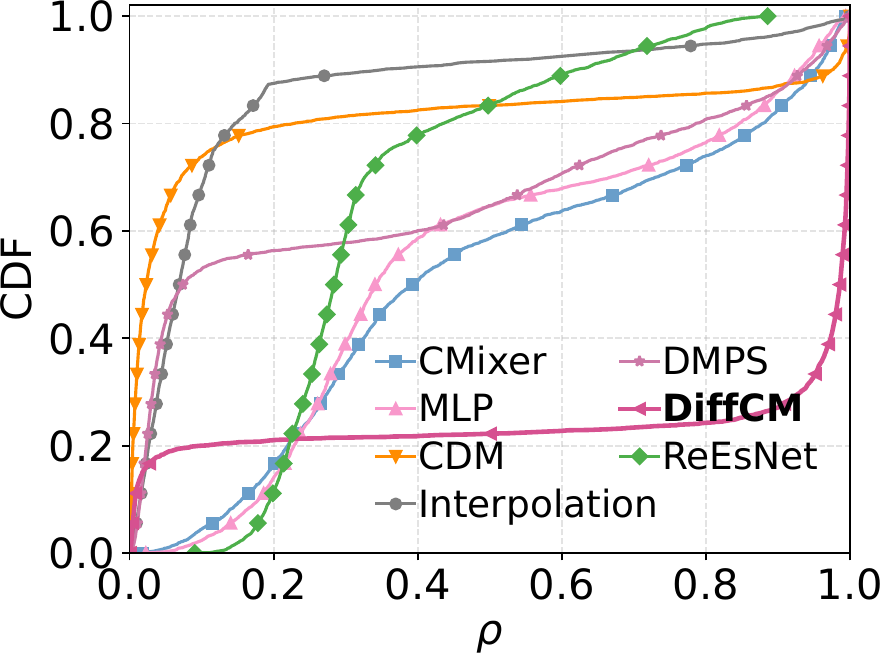} \label{fig_2x4_rho_cdf}} 
    \subfloat[8$\times$16]{\includegraphics[width=0.49\linewidth]{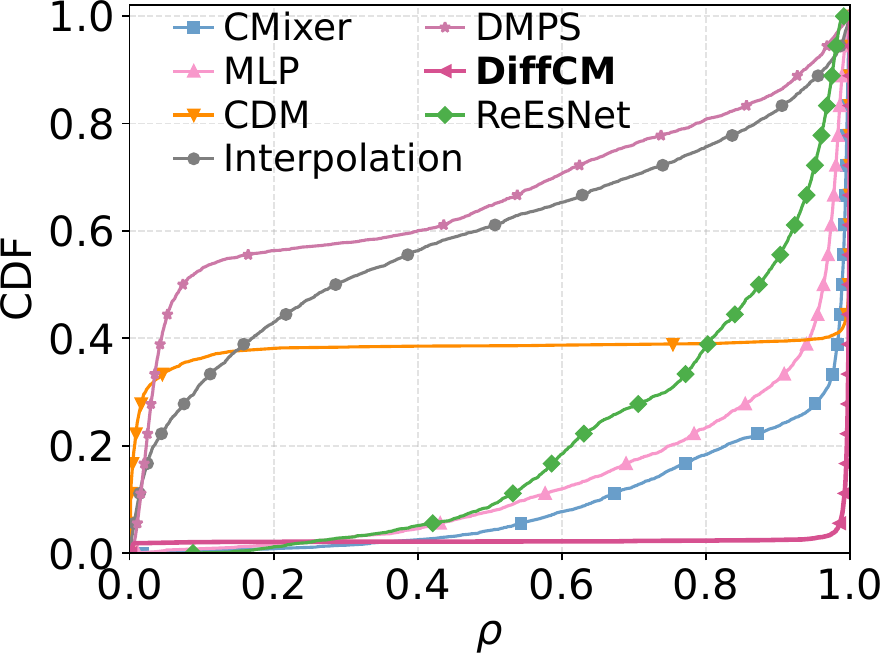}\label{fig_8x16_rho_cdf}} 
    \caption{CDF of $\rho$ under different pilot configurations.}
    \label{fig_cdf_rho}
\end{figure}

Figs.~\ref{fig_cdf} and~\ref{fig_cdf_rho} present the cumulative distribution
function (CDF) of the per-sample NMSE and cosine correlation $\rho$, respectively,
under the $2\times4$ and $8\times16$ pilot configurations.
In Fig.~\ref{fig_cdf}, the DiffCM curves are consistently shifted toward lower
NMSE values, indicating lower errors across a larger proportion of test samples.
DiffCM notably reduces large-error cases under the $2\times4$ configuration, and its
NMSE values become more concentrated near zero under the $8\times16$ configuration.
Fig.~\ref{fig_cdf_rho} complements the NMSE analysis by presenting the CDFs
of cosine correlation $\rho$.
Because a higher $\rho$ indicates greater similarity between the reconstructed
and ground-truth CSI, a right-shifted curve represents better performance.
DiffCM yields fewer low-correlation samples under the $2\times4$ configuration,
and its correlation values concentrate near one under the $8\times16$ configuration,
demonstrating consistently higher channel similarity than the baselines.
The NMSE and $\rho$ distributions jointly demonstrate that DiffCM
achieves both low reconstruction error and high channel similarity
across different pilot configurations.


\begin{figure}[tb]
    \centering
    \includegraphics[width=0.95\linewidth]{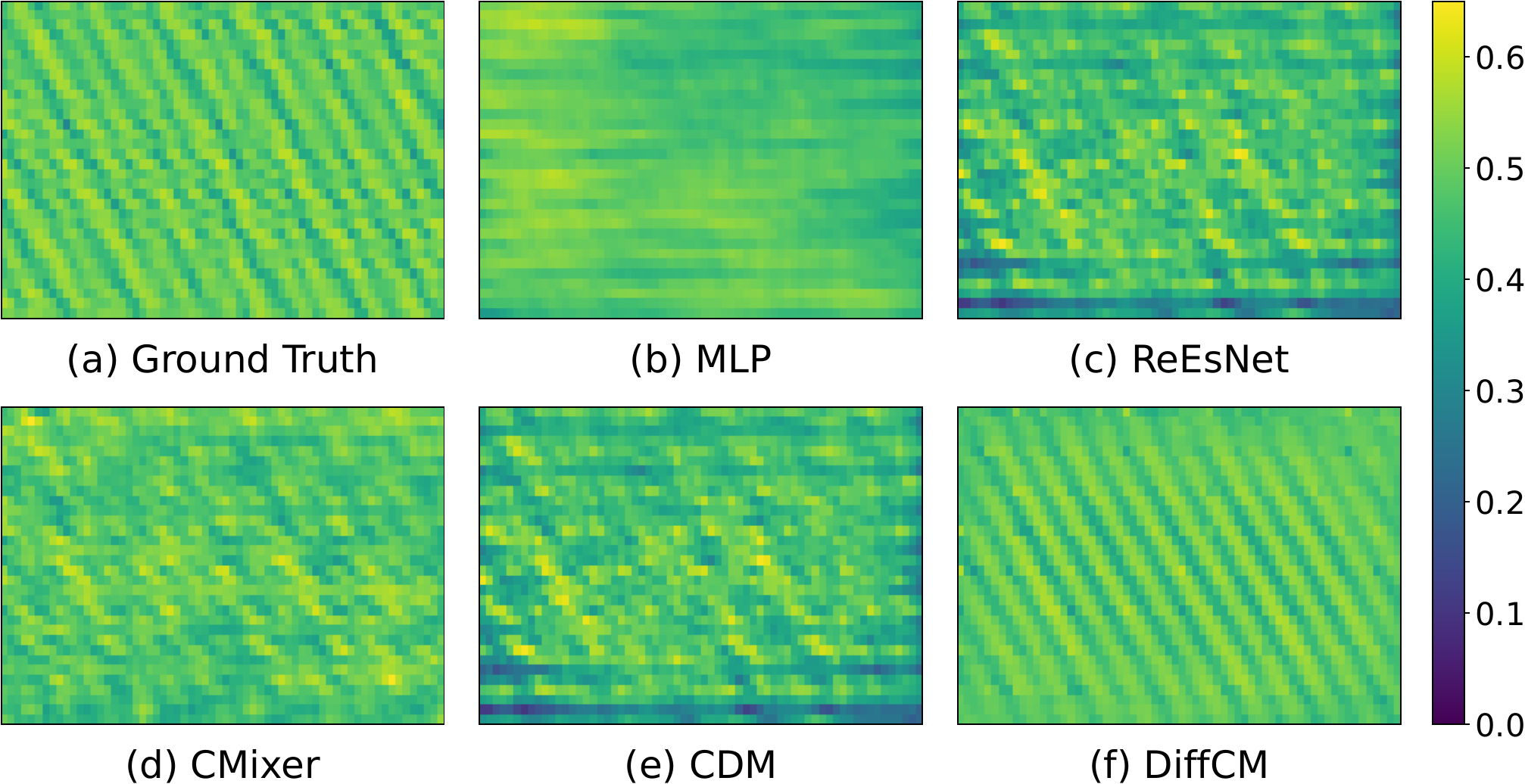}
    \caption{Visualization of the ground truth and reconstructed
        CSI amplitude matrices.}
    \label{fig_visulization}
\end{figure}

We further visualize the CSI reconstructed by different methods under the $8\times16$
pilot pattern, as shown in Fig.~\ref{fig_visulization}.
The ground truth CSI exhibits clear diagonal variations and regularly distributed
amplitude patterns across the antenna-frequency plane.
MLP produces an overly smoothed result that retains only coarse variations,
whereas ReEsNet and CMixer introduce noticeable irregular fluctuations
and distort the dominant diagonal pattern.
CDM captures some periodic variations, but its reconstructed pattern remains
inconsistent with the ground truth.
By comparison, DiffCM provides the closest visual match to the ground truth,
accurately reproducing the dominant diagonal variations and preserving
the overall amplitude distribution.
The visualization further demonstrates the capability of DiffCM
to maintain the spatial-frequency characteristics of CSI during channel completion,
consistent with the quantitative results reported above.

\begin{table}[b]
\centering  

\caption{Channel Mapping Performance under Unseen Pilot Patterns.}   

\footnotesize
\begin{tabular}{ccccc}
\toprule  

\multicolumn{1}{l}{\multirow{2}{*}{\textbf{Methods}}} 
 &\multicolumn{2}{c}{\textbf{4$\times$4}}
 &\multicolumn{2}{c}{\textbf{8$\times$8}}
\\

 \cmidrule(lr){2-3} \cmidrule(lr){4-5} 

 &{NMSE}$\downarrow$  & ${\rho}\uparrow$ 
 &{NMSE}$\downarrow$  & ${\rho}\uparrow$
\\

\cmidrule(lr){1-1} \cmidrule(lr){2-3} \cmidrule(lr){4-5} 

Interpolation	&{1.4595} 	&{0.2080} 	&{1.3934} 	&{0.4126}	\\				
CDM	\cite{CDM} &{1.7800} 	&\underline{0.3165} 	&{1.2523} 	&\underline{0.6196}	\\	
DMPS \cite{DMPS}	&\underline{1.1025} 	&{0.2730} 	&\underline{1.1391} 	&{0.3846}	\\	
\textbf{DiffCM}	&\textbf{0.4533} 	&\textbf{0.8335} 	&\textbf{0.1152} 	&\textbf{0.9562}\\	
\textbf{Improv.}	&\textbf{58.88\%} 	&\textbf{163.35\%} 	&\textbf{89.89\%} 	&\textbf{54.33\%}\\	

\bottomrule   
\end{tabular}
\label{tab_general_pilot}
\end{table}

\begin{table}[!t]
\centering
\caption{Results of ablation study.}
\label{tab_abla}
\footnotesize
\setlength{\tabcolsep}{0pt}
\begin{tabular*}{\columnwidth}{@{\extracolsep{\fill}}*{7}{c}}
\toprule

\multirow{2}{*}{\textbf{Methods}}
& \multicolumn{2}{c}{\textbf{2$\times$4}}
& \multicolumn{2}{c}{\textbf{4$\times$8}}
& \multicolumn{2}{c}{\textbf{8$\times$16}} \\

\cmidrule(lr){2-3}
\cmidrule(lr){4-5}
\cmidrule(lr){6-7}

& NMSE$\downarrow$ & $\rho\uparrow$
& NMSE$\downarrow$ & $\rho\uparrow$
& NMSE$\downarrow$ & $\rho\uparrow$ \\

\midrule

DiffCM w/o Scene
& 1.0689 & 0.5311
& 0.4285 & 0.8106
& 0.1999 & 0.9050 \\

DiffCM w/o SCA  
& \underline{0.6246} & 0.6532
& 0.2280 & 0.8823
& \underline{0.0691} & \underline{0.9648} \\

DiffCM w/o PE  
& 1.0624 & 0.5589
& 0.3663 & 0.8371
& 0.1183 & 0.9431 \\

DiffCM w/o AD
& 0.6548 & \underline{0.7275}
& \underline{0.2250} & \underline{0.8987}
& 0.0746 & 0.9639 \\

\textbf{DiffCM}
& \textbf{0.5329} & \textbf{0.7575}
& \textbf{0.1971} & \textbf{0.9087}
& \textbf{0.0523} & \textbf{0.9747} \\

\bottomrule
\end{tabular*}
\end{table}

\subsection{Generalization to Unseen Scenes}

Table~\ref{tab_general_scen} reports the channel mapping performance
on 50 unseen scenes.
Compared with the overall results in Table~\ref{tab_overall}, all methods exhibit
some performance degradation when encountering propagation characteristics
from previously unseen scenes.
Incorporating scene information generally improves the reconstruction
accuracy of CMixer, MLP, and ReEsNet across different pilot settings,
demonstrating the benefits of exploiting environmental information
for channel mapping in unseen scenes.
Nevertheless, even when these baselines are provided with the same
scene embeddings as DiffCM, DiffCM consistently achieves the lowest
NMSE and the highest $\rho$ across all pilot configurations.
These results demonstrate the effectiveness of DiffCM in exploiting
both scene information and intrinsic channel correlations,
enabling stronger generalization to unseen propagation environments.

\begin{figure}[tb]
    \centering
    \vspace{-4mm}
    \includegraphics[width=0.95\linewidth]{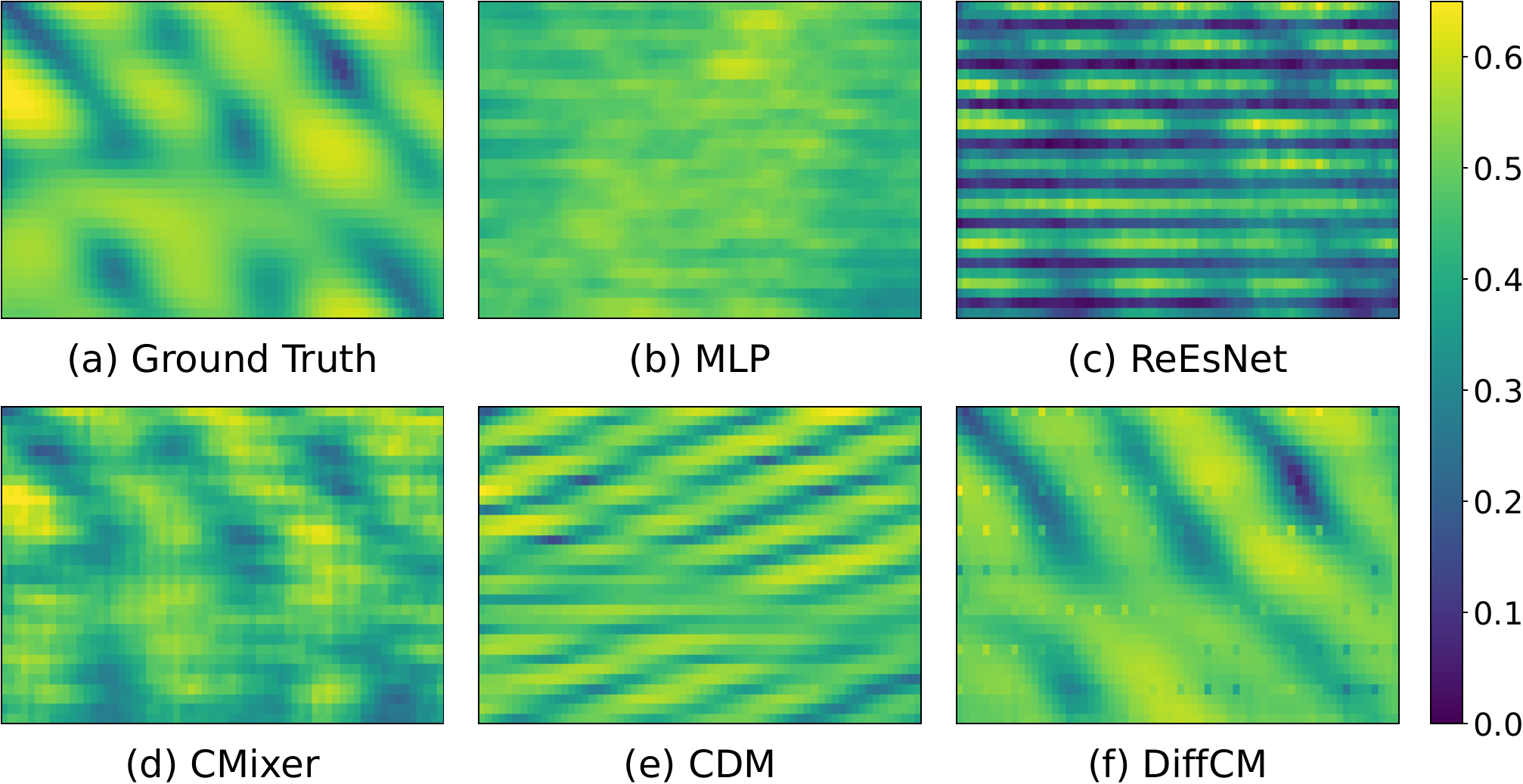}
    \caption{Visualization of the ground truth and reconstructed CSI amplitude
        matrices under an unseen scene.}
    \label{fig_unseen_visulization}
\end{figure}

Fig.~\ref{fig_unseen_visulization} further compares the reconstructed CSI amplitude
matrices in a representative unseen scene.
While the baselines exhibit excessive smoothing, structural distortion,
or artifacts, DiffCM more faithfully preserves the dominant amplitude
patterns of the ground-truth CSI.
These results demonstrate the strong scene generalization of DiffCM.
We attribute this to the useful propagation-related information provided
by the scene encoding.

\subsection{Generalization to Unseen Pilot Patterns}
We further evaluate generalization to unseen pilot configurations,
namely the $4\times4$ and $8\times8$ pilot patterns.
Since MLP, ReEsNet, and CMixer are designed for fixed pilot layouts and cannot
be directly applied to unseen patterns, we compare DiffCM with interpolation
and two diffusion-based baselines, CDM and DMPS.
As shown in Table~\ref{tab_general_pilot}, DiffCM consistently outperforms
all baselines under both settings.
Specifically, DiffCM reduces the NMSE from the best baseline values of $1.1025$
and $1.1391$ to $0.4533$ and $0.1152$ under the $4\times4$ and $8\times8$ patterns,
respectively, while achieving cosine correlations of $0.8335$ and $0.9562$.
These results show that DiffCM still exhibits substantial performance advantages
under unseen pilot patterns, indicating that the proposed pilot structure encoding
can capture relationships among different pilot layouts for improving the adaptation
and generalization ability to different pilot configurations.


\subsection{Ablation Study}

We compare DiffCM with four variants to evaluate the contribution
of its key components, as shown in Table~\ref{tab_abla}.
\textit{DiffCM w/o Scene} removes the propagation-oriented scene
encoding module and excludes the scene embedding from the global
conditioning vector, leaving only the pilot-scale representation
and timestep embedding for adaptive modulation.
\textit{DiffCM w/o SCA} replaces the scene encoder pretrained
via cross-modal contrastive learning with a encoder
that directly extracts scene embeddings from building layouts
without explicit alignment with CSI representations.
\textit{DiffCM w/o PE} removes the proposed pilot phase-scale
encoding while retaining the binary pilot mask and partially
observed CSI as inputs.
\textit{DiffCM w/o AD} removes the angle-delay modeling module
that exploits the sparsity and local clustering of CSI in the
angle-delay domain, reducing the dual-domain denoising network to spatial-frequency modeling only.

As shown in Table~\ref{tab_abla}, all four variants exhibit
performance degradation across all pilot configurations.
Removing scene information leads to the most substantial
performance drop.
Among these variants, \textit{DiffCM w/o Scene} exhibits the most
significant performance degradation, highlighting the importance
of scene information for channel reconstruction.
Compared with \textit{DiffCM w/o Scene}, \textit{DiffCM w/o SCA}
achieves considerable improvements, indicating that
building layouts provide useful information about the underlying
propagation environment. Although \textit{DiffCM w/o SCA} considerably outperforms
\textit{DiffCM w/o Scene}, it still falls behind DiffCM,
indicating that cross-modal alignment helps extract
propagation-relevant features from building layouts.
The performance degradation of \textit{DiffCM w/o PE} further
demonstrates the effectiveness of the proposed pilot phase-scale
encoding. 
Despite retaining the binary pilot mask and observed CSI,
\textit{DiffCM w/o PE} suffers a substantial increase in NMSE
from $0.5329$ to $1.0624$ under the $2\times4$ pilot setting.
This indicates that explicitly characterizing relative pilot
positions and sampling scales facilitates the exploitation
of channel correlations across pilot configurations.
Moreover, the consistent gains over \textit{DiffCM w/o AD}
demonstrate the complementary benefits of exploiting
the sparsity and local clustering of CSI in the angle-delay domain.
These benefits are particularly evident under the sparse
$2\times4$ pilot setting, where limited observations make
additional propagation and structural information more valuable.
These ablation results demonstrate that the proposed modules jointly improve
the accuracy and adaptability of DiffCM.




\subsection{Robustness Analysis}
\begin{figure}[tb]
    \centering
    \subfloat[NMSE]{\includegraphics[width=0.5\linewidth]{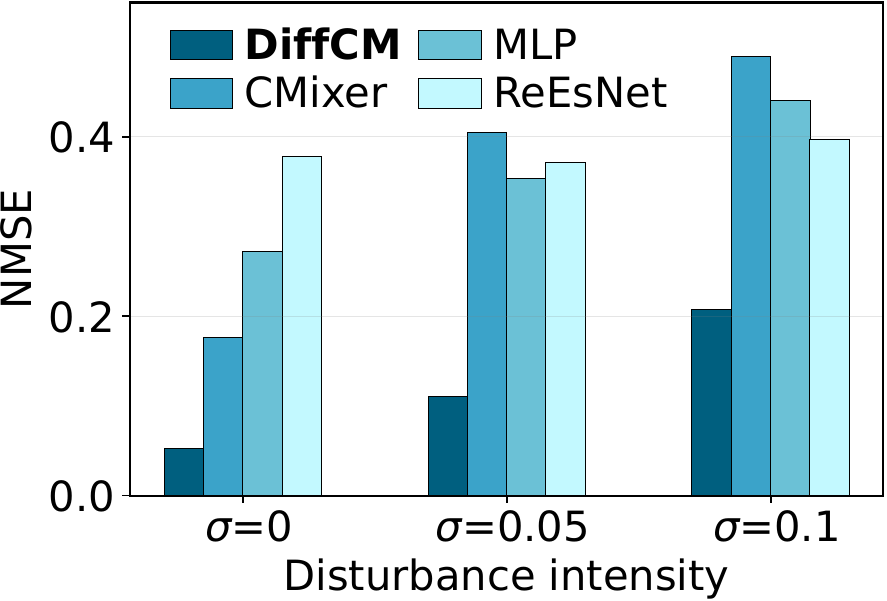} \label{fig_nmse_noise}} 
    \subfloat[$\rho$]{\includegraphics[width=0.5\linewidth]{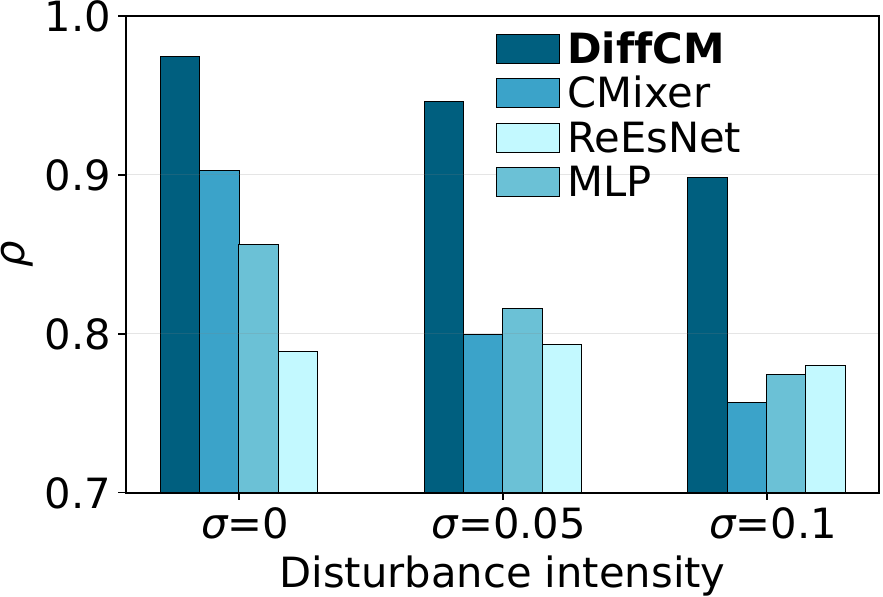}\label{fig_rho_noise}} 
    \caption{Performance analysis under different disturbance intensities. }
    \label{fig_noise}
\end{figure}

In practical applications, CSI values at pilot positions may deviate
from their ideal values due to noise, interference, algorithm approximation, etc.
We evaluate robustness by perturbing the input pilot CSI.
Following \cite{channel_deduction}, we introduce multiplicative perturbations
as $\widetilde{\mathbf{H}}_{p}=\mathbf{H}_{p}\odot\mathbf{D}$,
where $\mathbf{H}_p$ and $\widetilde{\mathbf{H}}_p$ denote the ideal pilot CSI matrix
and its perturbed version, respectively, and $\odot$ denotes the Hadamard product.
The entries of the perturbation matrix $\mathbf{D}$ are independently sampled
from $\mathcal{N}(1,\sigma^2)$, where $\sigma$ controls the deviation of the disturbed
pilot CSI from its ideal value.
Fig.~\ref{fig_noise} presents the robustness results
under the $8\times16$ pilot configuration.
As the disturbance intensity increases, all methods experience performance
degradation, indicating that inaccurate pilot CSI makes complete CSI
reconstruction more challenging.
Nevertheless, DiffCM consistently achieves the lowest NMSE and the highest
cosine correlation under all disturbance levels.
These results highlight DiffCM's superior robustness to input perturbations
for CSI reconstruction.


\subsection{Complexity Analysis}
\begin{figure}[tb]
    \centering
    \subfloat[NMSE and latency.]{%
        \includegraphics[width=0.5\linewidth]{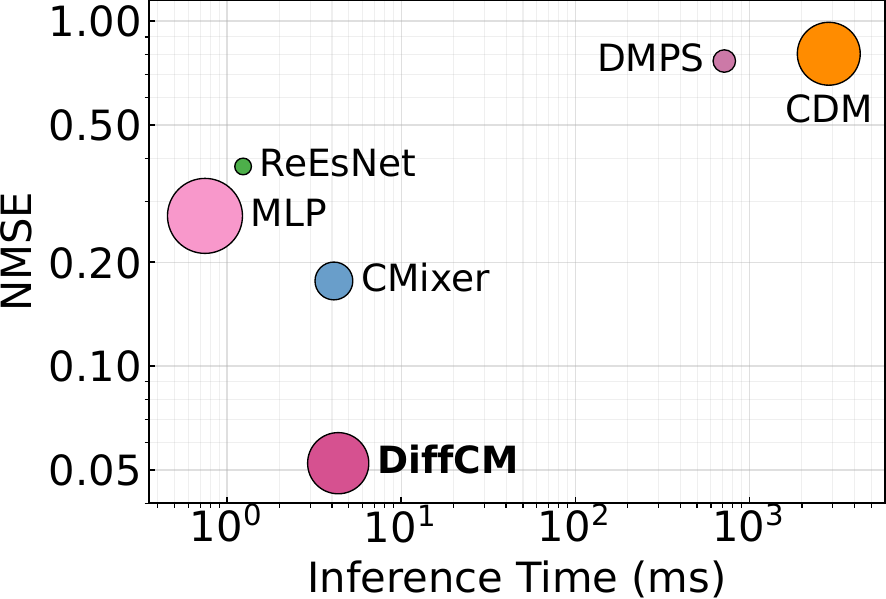}%
        \label{fig_nmse_latency}}%
    \subfloat[$\rho$ and latency.]{%
        \includegraphics[width=0.5\linewidth]{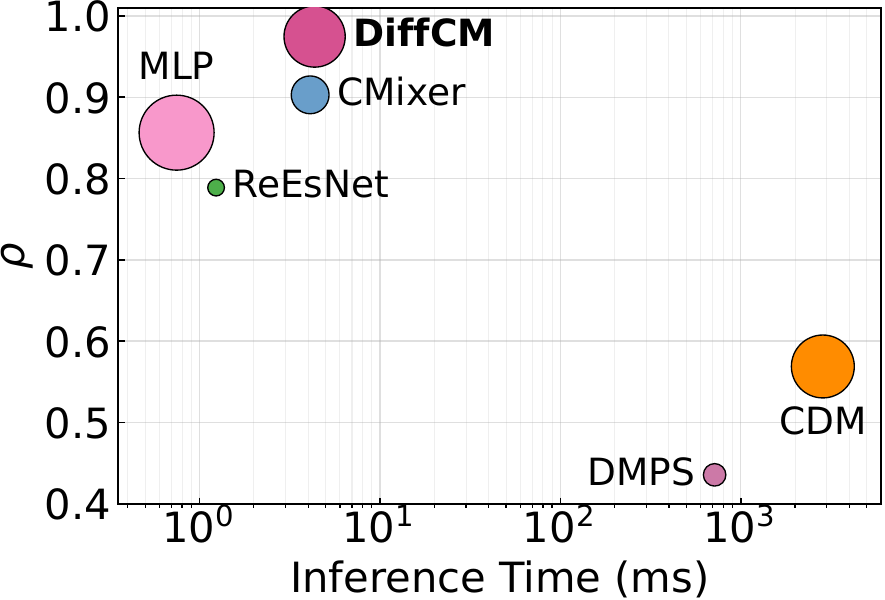}%
        \label{fig_rho_latency}}
    \caption{Channel reconstruction accuracy versus inference latency.
        Larger circles indicate more model parameters.}
    \label{fig_latency}
    \vspace{-2mm}
\end{figure}

Fig.~\ref{fig_latency} compares the channel mapping performance,
inference latency, and model parameter counts.
For a fair comparison, the inference latency of all methods
is measured with a batch size of $1$ and reported as the average
time to reconstruct the complete CSI matrix
for a single sample.
Deterministic baselines, including MLP, ReEsNet, and CMixer,
exhibit relatively low latency but limited reconstruction accuracy.
In contrast, diffusion-based baselines such as CDM and DMPS
incur substantially higher latency due to iterative denoising.
DiffCM reconstructs the complete CSI in a single denoising step, reducing inference
latency by more than two orders of magnitude compared with
the diffusion-based baselines.
Moreover, DiffCM achieves the lowest NMSE and the highest
cosine correlation $\rho$ among all evaluated methods
with a moderate parameter count and an average per-sample
latency comparable to that of deterministic networks.

\section{Conclusions} \label{sec6}
In this paper, we studied scene- and pilot-adaptive channel mapping
and proposed DiffCM, a physics-inspired conditional diffusion framework designed
to handle variations in both propagation scenes and pilot configuration.
DiffCM employs propagation-oriented scene encoding to derive propagation-relevant
conditions from building layouts and pilot-structure encoding to characterize
grid-pilot patterns in a phase-scale form.
It further incorporates a dual-domain denoising network to capture coupled
spatial-frequency correlations and the sparsity and local clustering of CSI
in the angle-delay domain.
Experiments on the multi-scene DeepMIMO datasets showed that DiffCM outperformed
representative baselines in terms of NMSE and cosine correlation.
Further evaluations on unseen scenes and pilot patterns demonstrated DiffCM's
capability to generalize across propagation environments and pilot configurations.



DiffCM still has limitations in generalizing to arbitrary pilot patterns.
Specifically, DiffCM generalizes well to novel combinations of known
pilot spacings, as the proposed phase-scale encoding exploits the
periodic relative-position structure shared across different pilot
grids while explicitly characterizing their sampling scales.
However, when the pilot spacing along either the antenna or frequency
dimension is entirely unseen during training, the learned channel
correlations may transfer less effectively.
Generalization to such pilot spacings remains a challenging problem
that the current framework has yet to fully address.
In future work, we will investigate how to better exploit intrinsic
channel correlations across varying sampling scales to extend
generalization to an even broader range of pilot patterns.



\bibliographystyle{IEEEtran}
\bibliography{ref}

@article{CMixer,
  title={Channel mapping based on interleaved learning with complex-domain MLP-mixer},
  author={Chen, Zirui and Zhang, Zhaoyang and Yang, Zhaohui and Liu, Lei},
  journal={IEEE Wireless Communications Letters},
  volume={13},
  number={5},
  pages={1369--1373},
  year={2024},
  publisher={IEEE}
}

@article{jiang2024physics,
  title={Physics-informed neural networks for path loss estimation by solving electromagnetic integral equations},
  author={Jiang, Fenyu and Li, Tong and Lv, Xingzai and Rui, Hua and Jin, Depeng},
  journal={IEEE Transactions on Wireless Communications},
  volume={23},
  number={10},
  pages={15380--15393},
  year={2024},
  publisher={IEEE}
}

@article{ReEsNet,
  title={Deep residual learning meets {OFDM} channel estimation},
  author={Li, Lianjun and Chen, Hao and Chang, Hao-Hsuan and Liu, Lingjia},
  journal={IEEE Wireless Communications Letters},
  volume={9},
  number={5},
  pages={615--618},
  year={2019},
  publisher={IEEE}
}

@inproceedings{MLP,
  title={Deep learning for {TDD} and {FDD} massive {MIMO}: Mapping channels
    in space and frequency},
  author={Alrabeiah, Muhammad and Alkhateeb, Ahmed},
  booktitle={2019 53rd asilomar conference on signals, systems, and computers},
  pages={1465--1470},
  year={2019},
  organization={IEEE}
}

@article{CDM,
  title={Conditional Diffusion Model-Driven Generative Channels
    for Double {RIS}-Aided Wireless Systems},
  author={Ni, Yiyang and Zhang, Qi and Chen, Guangji and Cai, Yan and Li, Jun
    and Jin, Shi},
  journal={IEEE Transactions on Vehicular Technology},
  year={2025},
  publisher={IEEE}
}

@article{DMPS,
  title={Generative diffusion models for high dimensional channel estimation},
  author={Zhou, Xingyu and Liang, Le and Zhang, Jing and Jiang, Peiwen and Li, Yong
    and Jin, Shi},
  journal={IEEE Transactions on Wireless Communications},
  year={2025},
  publisher={IEEE}
}

@inproceedings{PD,
  title={Progressive Distillation for Fast Sampling of Diffusion Models},
  author={Salimans, Tim and Ho, Jonathan},
  booktitle={International Conference on Learning Representations},
  year      = {2022}
}

@article{channel_deduction,
  title={Channel deduction: A new learning framework to acquire channel from outdated
    samples and coarse estimate},
  author={Chen, Zirui and Zhang, Zhaoyang and Yang, Zhaohui and Huang, Chongwen
    and Debbah, Merouane},
  journal={IEEE Journal on Selected Areas in Communications},
  volume={43},
  number={3},
  pages={944--958},
  year={2025},
  publisher={IEEE}
}

@article{DeepMIMO,
  title={{DeepMIMO}: A generic deep learning dataset for millimeter wave
    and massive MIMO applications},
  author={Alkhateeb, Ahmed},
  journal={arXiv preprint arXiv:1902.06435},
  year={2019}
}

@inproceedings{DDIM,
  title     = {Denoising Diffusion Implicit Models},
  author    = {Song, Jiaming and Meng, Chenlin and Ermon, Stefano},
  booktitle = {International Conference on Learning Representations},
  year      = {2021}
}

@inproceedings{set_transformer,
  title={Set transformer: A framework for attention-based
    permutation-invariant neural networks},
  author={Lee, Juho and Lee, Yoonho and Kim, Jungtaek and Kosiorek, Adam
    and Choi, Seungjin and Teh, Yee Whye},
  booktitle={International conference on machine learning},
  pages={3744--3753},
  year={2019},
  organization={PMLR}
}

@inproceedings{radford2021learning,
  title={Learning transferable visual models from natural language supervision},
  author={Radford, Alec and Kim, Jong Wook and Hallacy, Chris and Ramesh, Aditya
    and Goh, Gabriel and Agarwal, Sandhini and Sastry, Girish and Askell, Amanda
    and Mishkin, Pamela and Clark, Jack and others},
  booktitle={International conference on machine learning},
  pages={8748--8763},
  year={2021},
  organization={PmLR}
}

@inproceedings{DiT,
  title={Scalable diffusion models with transformers},
  author={Peebles, William and Xie, Saining},
  booktitle={Proceedings of the IEEE/CVF international conference on computer vision},
  pages={4195--4205},
  year={2023}
}

@article{soltani2019deep,
  title={Deep learning-based channel estimation},
  author={Soltani, Mehran and Pourahmadi, Vahid and Mirzaei, Ali and Sheikhzadeh, Hamid},
  journal={IEEE Communications Letters},
  volume={23},
  number={4},
  pages={652--655},
  year={2019},
  publisher={IEEE}
}

@inproceedings{kang2024cross,
  title={Cross-shaped separated spatial-temporal unet transformer
    for accurate channel prediction},
  author={Kang, Hua and Hu, Qingyong and Chen, Huangxun and Huang, Qianyi
    and Zhang, Qian and Cheng, Min},
  booktitle={IEEE INFOCOM 2024-IEEE Conference on Computer Communications},
  pages={2079--2088},
  year={2024},
  organization={IEEE}
}

@inproceedings{kumar2023shallow,
  title={Shallow neural networks for channel estimation in multi-antenna systems},
  author={Kumar, Dheeraj Raja and Ant{\'o}n-Haro, Carles and Mestre, Xavier},
  booktitle={IEEE INFOCOM 2023-IEEE Conference on Computer Communications
    Workshops (INFOCOM WKSHPS)},
  pages={1--6},
  year={2023},
  organization={IEEE}
}

@inproceedings{wen2025wrf,
  title={{WRF-GS}: Wireless radiation field reconstruction with 3d gaussian splatting},
  author={Wen, Chaozheng and Tong, Jingwen and Hu, Yingdong and Lin, Zehong
    and Zhang, Jun},
  booktitle={IEEE INFOCOM 2025-IEEE Conference on Computer Communications},
  pages={1--10},
  year={2025},
  organization={IEEE}
}

@article{SGM,
  title={{MIMO} channel estimation using score-based generative models},
  author={Arvinte, Marius and Tamir, Jonathan I},
  journal={IEEE Transactions on Wireless Communications},
  volume={22},
  number={6},
  pages={3698--3713},
  year={2023},
  publisher={IEEE}
}

@article{GDR,
  title={Generative diffusion receivers: Achieving pilot-efficient
    {MIMO-OFDM} communications},
  author={Yang, Yuzhi and Alhussein, Omar and Arani, Atefeh Hajijamali
    and Zhang, Zhaoyang and Debbah, M{\'e}rouane},
  journal={IEEE Transactions on Network Science and Engineering},
  year={2026},
  publisher={IEEE}
}

@article{kuai2019structured,
  title={Structured turbo compressed sensing for downlink massive
    {MIMO-OFDM} channel estimation},
  author={Kuai, Xiaoyan and Chen, Lei and Yuan, Xiaojun and Liu, An},
  journal={IEEE Transactions on Wireless Communications},
  volume={18},
  number={8},
  pages={3813--3826},
  year={2019},
  publisher={IEEE}
}

@article{wen2018deep,
  title={Deep learning for massive {MIMO} {CSI} feedback},
  author={Wen, Chao-Kai and Shih, Wan-Ting and Jin, Shi},
  journal={IEEE Wireless Communications Letters},
  volume={7},
  number={5},
  pages={748--751},
  year={2018},
  publisher={IEEE}
}

@article{hu2020deep,
  title={Deep learning for channel estimation: Interpretation,
    performance, and comparison},
  author={Hu, Qiang and Gao, Feifei and Zhang, Hao and Jin, Shi and Li, Geoffrey Ye},
  journal={IEEE Transactions on Wireless Communications},
  volume={20},
  number={4},
  pages={2398--2412},
  year={2021},
  publisher={IEEE}
}

@article{gao2021deep,
  title={Deep learning-based channel estimation for massive {MIMO}
    with hybrid transceivers},
  author={Gao, Jiabao and Zhong, Caijun and Li, Geoffrey Ye and Zhang, Zhaoyang},
  journal={IEEE Transactions on Wireless Communications},
  volume={21},
  number={7},
  pages={5162--5174},
  year={2022},
  publisher={IEEE}
}

@article{guo2023robust,
  title={Robust deep learning for uplink channel estimation in cellular network
    under inter-cell interference},
  author={Guo, Huayan and Lau, Vincent KN},
  journal={IEEE Journal on Selected Areas in Communications},
  volume={41},
  number={6},
  pages={1873--1887},
  year={2023},
  publisher={IEEE}
}

@article{ye2017power,
  title={Power of deep learning for channel estimation and signal detection
    in {OFDM} systems},
  author={Ye, Hao and Li, Geoffrey Ye and Juang, Biing-Hwang},
  journal={IEEE Wireless Communications Letters},
  volume={7},
  number={1},
  pages={114--117},
  year={2018},
  publisher={IEEE}
}

@article{marzetta2010noncooperative,
  title={Noncooperative cellular wireless with unlimited numbers
    of base station antennas},
  author={Marzetta, Thomas L},
  journal={IEEE transactions on wireless communications},
  volume={9},
  number={11},
  pages={3590--3600},
  year={2010},
  publisher={IEEE}
}

@article{larsson2014massive,
  title={Massive {MIMO} for next generation wireless systems},
  author={Larsson, Erik G and Edfors, Ove and Tufvesson, Fredrik and Marzetta, Thomas L},
  journal={IEEE communications magazine},
  volume={52},
  number={2},
  pages={186--195},
  year={2014},
  publisher={IEEE}
}

@article{ngo2013energy,
  title={Energy and spectral efficiency of very large multiuser MIMO systems},
  author={Ngo, Hien Quoc and Larsson, Erik G and Marzetta, Thomas L},
  journal={IEEE Transactions on Communications},
  volume={61},
  number={4},
  pages={1436--1449},
  year={2013},
  publisher={IEEE}
}

@inproceedings{li2022d,
  title={D 2 BF—Data-driven beamforming in MU-MIMO with channel estimation uncertainty},
  author={Li, Shaoran and Jiang, Nan and Chen, Yongce and Hou, Y Thomas
    and Lou, Wenjing and Xie, Weijun},
  booktitle={IEEE INFOCOM 2022-IEEE Conference on Computer Communications},
  pages={120--129},
  year={2022},
  organization={IEEE}
}

@inproceedings{chen2022m,
  title={{M 3}: A sub-millisecond scheduler for multi-cell {MIMO} networks
    under {C-RAN} architecture},
  author={Chen, Yongce and Hou, Y Thomas and Lou, Wenjing and Reed, Jeffrey H
    and Kompella, Sastry},
  booktitle={IEEE INFOCOM 2022-IEEE Conference on Computer Communications},
  pages={130--139},
  year={2022},
  organization={IEEE}
}

@techreport{3GPP38901,
  author={{3GPP}},
  title={Study on Channel Model for Frequencies from 0.5 to 100 GHz},
  institution={3rd Generation Partnership Project {(3GPP)}},
  type={Technical Report},
  number={TR 38.901},
  version={16.1.0},
  year={2020}
}

@article{liu2012cost,
  title={The {COST} 2100 {MIMO} channel model},
  author={Liu, Lingfeng and Oestges, Claude and Poutanen, Juho and Haneda, Katsuyuki
    and Vainikainen, Pertti and Quitin, Fran{\c{c}}ois and Tufvesson, Fredrik
    and De Doncker, Philippe},
  journal={IEEE Wireless Communications},
  volume={19},
  number={6},
  pages={92--99},
  year={2012},
  publisher={IEEE}
}

@article{park2015iterative,
  title={Iterative channel estimation using virtual pilot signals
    for {MIMO-OFDM} systems},
  author={Park, Sunho and Shim, Byonghyo and Choi, Jun Won},
  journal={IEEE Transactions on Signal Processing},
  volume={63},
  number={12},
  pages={3032--3045},
  year={2015},
  publisher={IEEE}
}

@article{li2000pilot,
  title={Pilot-symbol-aided channel estimation for {OFDM} in wireless systems},
  author={Li, Ye},
  journal={IEEE transactions on vehicular technology},
  volume={49},
  number={4},
  pages={1207--1215},
  year={2000},
  publisher={IEEE}
}

@article{biguesh2006training,
  title={Training-based {MIMO} channel estimation: A study of estimator tradeoffs
    and optimal training signals},
  author={Biguesh, Mehrzad and Gershman, Alex B},
  journal={IEEE transactions on signal processing},
  volume={54},
  number={3},
  pages={884--893},
  year={2006},
  publisher={IEEE}
}

@article{kang2024pilot,
  title={Pilot signal and channel estimator co-design for hybrid-field {XL-MIMO}},
  author={Kang, Yoonseong and Seo, Hyowoon and Choi, Wan},
  journal={IEEE Transactions on Communications},
  volume={73},
  number={4},
  pages={2719--2734},
  year={2024},
  publisher={IEEE}
}

@article{zhang2024channel,
  title={Channel estimation for movable-antenna {MIMO} systems via tensor decomposition},
  author={Zhang, Ruoyu and Cheng, Lei and Zhang, Wei and Guan, Xinrong
    and Cai, Yueming and Wu, Wen and Zhang, Rui},
  journal={IEEE Wireless Communications Letters},
  volume={13},
  number={11},
  pages={3089--3093},
  year={2024},
  publisher={IEEE}
}

@article{lin2021antenna,
  title={Deep learning-based antenna selection and {CSI} extrapolation
    in massive {MIMO} systems},
  author={Lin, Bo and Gao, Feifei and Zhang, Shun and Zhou, Ting and Alkhateeb, Ahmed},
  journal={IEEE Transactions on Wireless Communications},
  volume={20},
  number={11},
  pages={7669--7681},
  year={2021},
  publisher={IEEE}
}

@article{li2025extrapolation,
  title={Deep learning-based channel extrapolation for {5G} advanced massive {MIMO}:
    Hardware prototype and experimental evaluation},
  author={Li, Hongyao and Wang, Mingjin and Han, Runyu and Wang, Ning and Wu, Huihui
    and Gu, Yuantao and Yuan, Wanmai and Gao, Feifei},
  journal={IEEE Transactions on Wireless Communications},
  volume={24},
  number={3},
  pages={1756--1771},
  year={2025},
  publisher={IEEE}
}

@article{zhang2024progressive,
  title={Deep learning based fully progressive image super-resolution scheme
    for channel estimation in OFDM systems},
  author={Zhang, Yang and Hou, Jun and Liu, Huaijie},
  journal={IEEE Transactions on Vehicular Technology},
  volume={73},
  number={6},
  pages={9021--9025},
  year={2023},
  publisher={IEEE}
}

@article{shen2023superresolution,
  title={Deep learning for super-resolution channel estimation in reconfigurable
    intelligent surface aided systems},
  author={Shen, Wenhan and Qin, Zhijin and Nallanathan, Arumugam},
  journal={IEEE Transactions on Communications},
  volume={71},
  number={3},
  pages={1491--1503},
  year={2023},
  publisher={IEEE}
}

@inproceedings{huang2026universal,
  title={A Universal Prompt-Guided Foundation Model for Multi-band Channel State Information Modeling},
  author={Huang, Zihan and Li, Tong and Lv, Xingzai and Rui, Hua and Li, Yong},
  booktitle={ICC 2026-IEEE International Conference on Communications},
  pages={1--6},
  year={2026},
  organization={IEEE}
}

@article{jiang2025unirm,
  title={{UniRM}: A Universal Large Model for Multiband {3D} Radio Map Construction},
  author={Jiang, Xinyue and Li, Tong and Xiao, Zhu and Chen, Ke and Ma, Shuai and Wang, Zhaocheng and Li, Keqin},
  journal={IEEE Journal on Selected Areas in Communications},
  year={2025},
  publisher={IEEE}
}

@article{jiang2026pihg,
  title={{PIHG}: Physics-Inspired Heterogeneous Graph Neural Networks for Multi-band Radio Map Prediction},
  author={Jiang, Xinyue and Li, Tong and Xiao, Zhu and Chen, Ke and Tai, Andy Chi Lok and Tang, Zhuo and Li, Kenli},
  journal={IEEE Transactions on Wireless Communications},
  year={2026},
  publisher={IEEE}
}

@article{huang2026diffrm,
  title={{DiffRM}: A Multi-Modal Generative Foundation Model for Multi-band Radio Map Construction},
  author={Huang, Zihan and Li, Tong and Lv, Xingzai and Rui, Hua and Song, Yizhang and Li, Yong},
  journal={arXiv preprint arXiv:2611.40287},
  year={2026}
}

@article{liu2026joint,
  title={Joint energy-efficient and throughput optimization in large-scale mobile networks via safe hierarchical {MARL}},
  author={Liu, Haoqiang and Li, Tong and Huang, Wenzhen and Niyato, Dusit and Li, Yong},
  journal={IEEE Transactions on Wireless Communications},
  volume={25},
  pages={12112--12128},
  year={2026},
  publisher={IEEE}
}

@article{wang2026joint,
  title={Joint Beamwidth and Power Density Allocation for {ISAC}-Enabled {UAVs} in Low-Altitude Economy},
  author={Wang, Fengyi and Wang, Shilian and Xiao, Zhu and Li, Tong and Han, Zhu},
  journal={IEEE Transactions on Cognitive Communications and Networking},
  year={2026},
  publisher={IEEE}
}

@article{bai2026passive,
  title={Passive {UAV} Detection Based on Channel Estimation and Temporal Variation Network},
  author={Bai, Jing and Zhang, Zhuo and Xiao, Zhu and Zhou, Huaji and Hei, Yongqiang and Liu, Xiaohui and Li, Tong and Jiao, Licheng},
  journal={IEEE Transactions on Wireless Communications},
  volume={25},
  pages={14351--14366},
  year={2026},
  publisher={IEEE}
}

@article{yang2026bridging,
  title={Bridging Semantics and Signals: An {LLM}-Driven {MoE} Framework for Radio Map Prediction},
  author={Yang, Qi and Jiang, Xinyue and Li, Tong and Zhu, Chanchan and Gu, Shaolong and Xiao, Zhu},
  journal={arXiv preprint arXiv:2611.10573},
  year={2026}
}

@article{su2025gennet,
  title={{GenNet}: A generative {AI}-driven mobile network simulator for multi-objective network optimization with {RL}},
  author={Su, Weikang and Li, Tong and Huang, Wenzhen and Huang, Zihan and Li, Yong},
  journal={IEEE Transactions on Mobile Computing},
  year={2025},
  publisher={IEEE}
}

\end{document}